\documentclass{article}
\usepackage{amssymb}
\usepackage{amsmath}
\usepackage{amsthm}
\usepackage{color}
\usepackage[colorlinks]{hyperref}
\usepackage[a4paper]{geometry}

\newtheorem{theorem}{Theorem}[section]
\newtheorem{lemma}[theorem]{Lemma}
\newtheorem{proposition}[theorem]{Proposition}
\newtheorem{corollary}[theorem]{Corollary}

\theoremstyle{definition}

\newtheorem{example}{Example}[section]

\theoremstyle{remark}
\newtheorem{remark}{Remark}

\title{Minimal factorization of symmetric matrices over finite chain rings}
\author{Junmin An\thanks{junmin0518@sogang.ac.kr, Department of Mathematics and Institute for Mathematical and Data Sciences, Sogang University, Seoul, Korea}, Jon-Lark Kim\thanks{jlkim@sogang.ac.kr, Department of Mathematics and Institute for Mathematical and Data Sciences, Sogang University, Seoul, Korea}, Hongwei Liu\thanks{hwliu@ccnu.edu.cn, School of Mathematics and Statistics, Central China Normal University, Wuhan, China}, Jinquan Luo\thanks{luojinquan@ccnu.edu.cn, School of Mathematics and Statistics \& Hubei Key Laboratory of Mathematical
Sciences, Central China Normal University, Wuhan, China}}
\date{}

\begin{document}
\maketitle

\begin{abstract}
In this paper, we aim to extend the minimal matrix factorization problem introduced by Lempel to finite chain rings and establish its connection to the shortest self-orthogonal embedding problem for linear codes over finite chain rings. For finite chain rings of odd characteristic, we show that a factorization $A=BB^T$ always exists and completely determine the minimum number of columns of $B$. For finite chain rings of even characteristic, we provide conditions for the existence of such a factorization and establish tight bounds on the minimum number of columns of $B$ whenever a factorization exists. In particular, when the characteristic is two, we determine the exact minimum number of columns of $B$. We also apply these results to the shortest self-orthogonal embedding problem in coding theory. We determine the exact minimum number of columns that must be appended to a generator matrix to obtain a self-orthogonal code when the characteristic is odd or two, and obtain bounds when the characteristic is even and greater than two. Moreover, for a given self-orthogonal code over a finite chain ring, we provide a range of lengths such that, for every length in this range, there exists a code whose shortest self-orthogonal embedding is the given self-orthogonal code.

\textbf{Keywords}: finite chain ring, symmetric matrix, minimal factorization, embeddings of codes, self-orthogonal code
\end{abstract}

\section{Introduction}
The minimal factorization problem, which concerns determining the minimum number of columns of a matrix $B$ satisfying $A=BB^T$ for a given symmetric matrix $A$ and constructing such a matrix $B$, was first introduced by Lempel~\cite{L-1975}. Since then, the minimal matrix factorization problem has been actively studied due to its close connections with various fields, including coding theory, frame theory, and quantum computation. Seroussi and Lempel~\cite{SL-1980} extended the results on minimal matrix factorization over the binary field to arbitrary finite fields. Weinberger and Lempel~\cite{WL-1990} investigated conditions for the existence of a factorization $A=BB^T$ under the additional requirement that $B$ be circulant. Furthermore, Dumas et al.~\cite{DPS-2020} developed an efficient algorithm for computing matrix products of the form $AA^T$ by exploiting Lempel's results on minimal matrix factorization. In connection with coding theory, Seroussi and Lempel related the minimal matrix factorization problem to the maximum-likelihood decoding of Reed–Muller codes~\cite{SL-1983}, and Janusz~\cite{J-2007} established a connection between minimal matrix factorization and the construction and classification of self-dual codes. Baker et al.~\cite{BBBBM-2018} extended the study of symmetric matrix factorization by investigating conditions under which a given symmetric idempotent matrix can be the Gram matrix of a Parseval frame. In quantum computation, Campbell and Howard~\cite{CH-2017} reduced the problem of optimizing quantum gate synthesis to a minimal matrix factorization problem. Heyfron and Campbell~\cite{HC-2018} extended minimal symmetric matrix factorization from matrices to symmetric tensors and applied this result to quantum circuit optimization algorithms. Furthermore, Frembs et al.~\cite{FRCB-2023} established a connection between minimal matrix factorization and determining the minimum number of qubits required to compute certain quadratic Boolean functions.

Another connection between minimal matrix factorization and coding theory arises from the shortest self-orthogonal embedding problem, which has recently been actively studied. The shortest self-orthogonal embedding problem, first introduced in \cite{KC-2022,KKL-2021}, concerns embedding a linear code into a self-orthogonal code by appending the minimum number of columns to its generator matrix. This problem was later studied in \cite{AKKLW-arXiv1} through minimal matrix factorization. Subsequently, the problem was extended to codes over arbitrary finite fields, $\mathbb{Z}_4$, and $\mathbb{F}_q+u\mathbb{F}_q$ in \cite{WL-2026}, \cite{AKS-2026}, and \cite{AK-arXiv2}, respectively. Finite chain rings naturally generalize finite fields and rings such as $\mathbb{Z}/p^a\mathbb{Z}$, Galois rings, and $\mathbb{F}_q+u\mathbb{F}_q$, which have been widely studied in coding theory. Since their algebraic structures share many properties with those of finite fields, they allow a natural extension of the theory of linear codes. Consequently, coding theory over finite chain rings has played an important role in generalizing the results of coding theory beyond finite fields~\cite{DL-2004,HL-2000,NS-2000-1,NS-2000-2}. Motivated by these studies, we investigate the minimal matrix factorization problem over finite chain rings and its application to the shortest self-orthogonal embedding problem in coding theory.

In this paper, we study the minimum number of columns of a matrix $B$ such that $A=BB^T$ for a symmetric matrix $A$ over a finite chain ring $R$. When the characteristic of $R$ is odd, such a matrix $B$ always exists. Moreover, the minimum number of columns of $B$ is determined by the size of the nonzero part of a canonical form of $A$ under matrix congruence, the determinant of a certain submatrix reduced modulo the maximal ideal of $R$, and the anisotropic dimension of another submatrix reduced modulo the maximal ideal of $R$. When the characteristic of $R$ is even, we provide conditions for the existence of such a factorization in terms of the diagonal entries of $A$. Under this condition, we establish tight bounds on the minimum number of columns of $B$ in terms of the size of the nonzero part of a canonical form of $A$ under matrix congruence. In particular, when the characteristic of $R$ is two, we determine the exact minimum number of columns of $B$ using conditions on the diagonal entries of $A$. Applying these results, we determine the minimum number of columns required when the characteristic is odd or two, and obtain bounds when the characteristic is even and greater
than two, to embed a given code over a finite chain ring into a self-orthogonal code. Furthermore, for a self-orthogonal code with nonzero free rank, we provide a range of lengths such that, for every length in this range, there exists a code whose shortest self-orthogonal embedding is the given self-orthogonal code.

This paper is organized as follows. In Section 2, we provide preliminaries on finite chain rings and related rings, symmetric matrices, and quadratic forms. In Section 3, we study the minimal matrix factorization problem over finite chain rings of odd characteristic, while in Section 4, we consider the problem over finite chain rings of even characteristic. In Section 5, we discuss applications of minimal matrix factorization to coding theory. In Subsection 5.1, we provide preliminaries on codes over finite chain rings, and in Subsection 5.2, we apply our results on minimal matrix factorization over finite chain rings to the shortest self-orthogonal embedding problem for codes over these rings. We conclude our paper in Section 6.

\section{Preliminaries}
In this paper, all rings are assumed to be commutative rings with identity. A \textit{finite chain ring} is a nonzero finite ring whose ideals form a chain under inclusion. Throughout, let $R$ be a finite chain ring and denote its maximal ideal by $(\pi)$. Since $R$ is finite, its maximal ideal is nilpotent. The smallest positive integer $e$ such that $\pi^e=0$ is called the \textit{nilpotency index} of $R$. The ideals of $R$ are precisely
\[
R=(\pi^0)\supsetneq (\pi)\supsetneq (\pi^2)\supsetneq \cdots \supsetneq (\pi^e)=0.
\]
For any nonzero element $x\in R$, $x=u\pi^i$ for some unit $u$ and $0\le i<e$. Here, the exponent $i$ is uniquely determined.

The \textit{residue field} of $R$ is $F=R/(\pi)$. We denote the multiplicative group of nonzero elements of $F$ by $F^\times$. For $x\in R$, we denote by $\bar{x}$ its reduction modulo $(\pi)$. For a matrix $A$ over $R$, we denote by $\bar{A}$ the matrix obtained by reducing each entry of $A$ modulo $(\pi)$. An element $x\in R$ is a unit if and only if $\bar{x}$ is nonzero. Consequently, a square matrix $P$ over $R$ is invertible if and only if $\bar{P}$ is invertible over $F$. A symmetric matrix over $R$ is called \textit{unimodular} if it is invertible. For two matrices $A$ and $B$ over a ring $R$, we say that $A$ and $B$ are \textit{congruent}, and write $A\cong B$ if there exists an invertible matrix $P$ over $R$ such that $A=PBP^T$. The congruence of symmetric matrices over finite fields and finite chain rings of odd characteristic is given in~\cite{G-2010} and~\cite{CS-2009}, respectively.

\begin{theorem}[\cite{CS-2009,G-2010}]\label{cong-chain-odd}
    Let $A$ be a symmetric matrix over either a finite field $F$ of odd characteristic or a finite chain ring $R$. If $A$ is a non-singular matrix of rank $r$ over $F$, then
    \[
    A\cong\begin{cases}
        I_r, & \text{if }\det A\in (F^\times)^2,\\
        I_{r-1}\oplus [z], &\text{if }\det A\notin (F^\times)^2,
    \end{cases}
    \]
    for some $z\in F^\times\backslash (F^\times)^2$ and the $r\times r$ identity matrix $I_r$. If $A$ is a matrix over $R$, then
    \[
    A\cong\begin{pmatrix}
        S_0 & & & & \\
        & \pi S_1 & & &\\
        & & \ddots & &\\
        & & & \pi^{e-1}S_{e-1} & \\
        & & & & \mathcal{O}
    \end{pmatrix}=\left(\bigoplus_{i=0}^{e-1}\pi^iS_i\right)\oplus \mathcal{O},
    \]
    where each nonempty $S_i$ is unimodular and symmetric. In both the finite field and finite chain ring cases, we call a matrix of the above form a \textit{canonical form} of the symmetric matrix $A$.
\end{theorem}

 For a commutative ring $T$ and a symmetric matrix $A$ over $T$, we define $\mathcal{B}_T(A)$ to be the free $T$-module $T^n$ equipped with the symmetric bilinear form $b_A$ given by $b_A(\mathbf{x}, \mathbf{y})=\mathbf{x}A\mathbf{y}^T$ for $\mathbf{x}, \mathbf{y}\in T^n$. For symmetric matrices $A, B\in M_n(T)$, an \textit{isometry} between $\mathcal{B}_T(A)$ and $\mathcal{B}_T(B)$ is a linear isomorphism $f:\mathcal{B}_T(A)\to \mathcal{B}_T(B)$ satisfying $b_B(f(\mathbf{x}), f(\mathbf{y}))=b_A(\mathbf{x},\mathbf{y})$ for $\mathbf{x}, \mathbf{y}\in T^n$. This condition is equivalent to $PBP^T=A$ for some invertible matrix $P$, that is, to the congruence of $A$ and $B$ over $T$. More generally, an $\textit{isometric embedding}$ is an injective linear map preserving the bilinear forms. Throughout this paper, we adopt the convention that the bilinear space corresponding to the $0\times 0$ matrix has dimension $0$ and determinant $1$.

Let $\mathbf{v}$ be a nonzero vector in a vector space $V$ over a field $F$ with symmetric bilinear form $b$. Then $\mathbf{v}$ is called an \textit{isotropic vector} if $b(\mathbf{v},\,\mathbf{v})=0$, and is called an \textit{anisotropic vector} otherwise. A \textit{bilinear space} $(V, b)$ is said to be \textit{isotropic} if it contains an isotropic vector, and is said to be \textit{anisotropic} otherwise. A subspace $W$ of $V$ is called a \textit{totally isotropic subspace} if $b(\mathbf{w}_1,\mathbf{w}_2)=0$ for all $\mathbf{w}_1,\mathbf{w}_2\in W$. A totally isotropic subspace $W$ of $V$ is called a \textit{maximal totally isotropic subspace} if there is no totally isotropic subspace of $V$ that properly contains $W$. A two-dimensional vector space $V$ over a field $F$ of odd characteristic with symmetric bilinear form $b$ is called a \textit{hyperbolic plane} if $(V, b)$ is non-singular and isotropic. A space is called \textit{hyperbolic} if it is an orthogonal sum of $t$ hyperbolic planes, and is denoted by $\mathbb{H}_t(F)$. Let
\[
K_t=\begin{pmatrix}
    \mathcal{O} & I_t\\I_t & \mathcal{O}
\end{pmatrix}.
\]
Then we have $\mathbb{H}_t(F)\cong \mathcal{B}_F(K_t)$. For a bilinear space $(V, b)$, if $b$ is nondegenerate on $V$, then we call $(V, b)$ \textit{non-singular}. For a non-singular subspace $U$ of $V$, $V$ decomposes as $V=U\oplus U^\perp$ where $U^\perp$ is the orthogonal complement of $U$ with respect to the bilinear form $b$.

\begin{theorem}[\cite{L-2005}]\label{Witt}
Let $V$ be a finite-dimensional vector space over a field $F$ with odd characteristic and $b$ be a symmetric bilinear form on $V$. Then $V$ splits into an orthogonal sum
\begin{equation}\label{Wittdecom}
(V_t, b|_{V_t})\perp (V_h, b|_{V_h})\perp (V_a, b|_{V_a})
\end{equation}
where $V_t$ is totally isotropic, $V_h$ is hyperbolic and $V_a$ is anisotropic.
\end{theorem}
If $V_h$ is the orthogonal sum of $w$ hyperbolic planes in the decomposition of equation~\ref{Wittdecom}, then $w$ is called the \textit{Witt index} of $(V, b)$. The dimension of $V_a$ is called the \textit{anisotropic dimension} of $V$. It is known that if $(V,b)$ is non-singular, then the Witt index $w$ is equal to the dimension of any maximal totally isotropic subspace of $V$.

A \textit{discrete valuation ring} $\mathcal{D}$ is a local principal ideal domain that is not a field. A generator $\omega$ of its maximal ideal is called a \textit{uniformizer}. Let $K=\operatorname{Frac}(\mathcal{D})$ be the field of fractions of $\mathcal{D}$. For any nonzero $x\in K$, it has a unique representation $x=\omega^ju$ for some $j\in \mathbb{Z}$ and unit $u\in \mathcal{D}^\times$. The \textit{valuation} of $x$ is defined as
\begin{equation}\label{eq-DVR}
\operatorname{val}_K(x)=j,
\end{equation}
and we set $\operatorname{val}_K(0)=\infty$. Then
\[
\mathcal{D}=\{x\in K~|~\operatorname{val}_K(x)\ge 0\}\quad\text{and}\quad
\mathcal{D}^\times=\{x\in K~|~\operatorname{val}_K(x)= 0\}.
\]
A sequence $(x_i)$ in $\mathcal{D}$ is \textit{Cauchy} if for every $N\ge 1$, there is $M$ such that $x_a-x_b\in (\omega^N)$ whenever $a, b\ge M$. The ring $\mathcal{D}$ is called \textit{complete} if every Cauchy sequence $(x_i)$ converges to some $x\in \mathcal{D}$, that is, for every $N\ge 1$, there is $M$ such that $x_n-x\in(\omega^N)$ whenever $n\ge M$. If $\mathcal{D}$ is a complete discrete valuation ring with finite residue field, then $K=\operatorname{Frac}(\mathcal{D})$ is a local field, and $\mathcal{D}$ is its ring of integers.

\begin{lemma}[\cite{D-1948}]\label{residuehyper}
    Let $\mathcal{D}$ be a complete discrete valuation ring with uniformizer $\omega$ and let $\operatorname{char}\mathcal{D}/(\omega)\ne 2$. Let $K=\operatorname{Frac}(\mathcal{D})$. For a non-singular symmetric matrix $A$ over $K$, $A$ is congruent to $U\oplus \omega V$ for some unimodular symmetric matrices $U, V$ over $\mathcal{D}$. In particular, $A$ is hyperbolic over $K$ if and only if $\bar{U}$ and $\bar{V}$ are hyperbolic over $\mathcal{D}/(\omega)$.
\end{lemma}

\begin{lemma}[\cite{HT-2008}]\label{TDVR-CDVR_lift}
    Let $A$ be a commutative Artinian local ring whose maximal ideal is principal. Then there exists a complete discrete valuation ring $\mathcal{D}$ such that $A\cong \mathcal{D}/(m^e)$ where $(m)$ is the maximal ideal of $\mathcal{D}$ and $e$ is the length of $A$ as an $A$-module.
\end{lemma}

\begin{remark}\label{DVRlift}
    Let $R$ be a finite chain ring. By Lemma~\ref{TDVR-CDVR_lift}, there is a complete discrete valuation ring $\mathcal{D}$ with a uniformizer $\omega_0$ such that there exists a surjection $\phi:\mathcal{D}\to R$ satisfying $\ker\phi=(\omega_0^e)$ where $e$ is the nilpotency index of $R$. Assume that $e>1$. Since $\phi(\omega_0)$ and $\pi$ generate the same maximal ideal of $R$, we have
    \[
    \pi=u\phi(\omega_0)
    \]
    for some unit $u\in R$. For $\tilde{u}$ such that $\phi(\tilde{u})=u$, define $\omega=\tilde{u}\omega_0$. Then $\ker\phi =(\omega^e)$ and $\phi(\omega)=\pi$.

    If $e=1$, then $R$ is a field. Set $\mathcal{D}=R[[\omega]]$, and define $\phi:\mathcal{D}\to R$ as
    \[
    \sum_{j\ge0}a_j\omega^j\longmapsto a_0.
    \]
    Then $\ker\phi=(\omega)$ and $\phi(\omega)=0$.
\end{remark}

\begin{lemma}[\cite{K-1969}]\label{conglift}
    Let $T$ be a complete commutative local ring with $2\in T^\times$, and let $m$ be its maximal ideal. For unimodular symmetric matrices $A$ and $B$ over $T$, if there is a matrix $\bar{P}$ over $T/m$ such that
    \[
    \bar{A}=\bar{P}\bar{B}\bar{P}^T,
    \]
    then $\bar{P}$ lifts to a matrix $P$ over $T$ satisfying
    \[
    A=PBP^T.
    \]
\end{lemma}

\begin{lemma}[\cite{I-1996}]\label{icaza-thm}
    Let $\mathcal{D}$ be the ring of integers of a local field $K$ with characteristic zero. For $n\ge 1$, let $\sum_{1}^r(\mathcal{D}, n)$ be the set of all sums of $r$ squares of $n$-ary linear forms over $\mathcal{D}$, and $\sum_{1}^\infty=\bigcup_{r=1}^\infty\sum_{1}^r(\mathcal{D}, n)$. Then
    \[
    \inf \left\{r~|~\sum_{1}^\infty(\mathcal{D}, n)\subseteq \sum_{1}^r(\mathcal{D}, n)\right\}\le n+3.
    \]
\end{lemma}
Lemma~\ref{icaza-thm} tells us that if a quadratic form in $n$ variables over $\mathcal{D}$ can be expressed as a sum of squares of linear forms over $\mathcal{D}$, then it can be expressed as a sum of at most $n+3$ such squares.

\section{Minimal factorization over finite chain rings of odd characteristic}
In this section, we assume that $R$ is a finite chain ring of odd characteristic. We write $F=R/(\pi)$, where $(\pi)$ is the maximal ideal of $R$ with nilpotency index $e$.

\begin{lemma}[\cite{S-2017}]\label{squaresum}
    Let $R$ be a finite local ring of odd characteristic, and $R^\times$ be the multiplicative group of units of $R$. If $-1$ is not the square of a unit in $R$, that is, $-1\notin (R^\times)^2$ and $z\in R^\times\backslash(R^\times)^2$, then there exist $x, y\in R^\times$ such that $z=(1+x^2)y^2$.
\end{lemma}

\begin{proposition}\label{simpledecomposition}
    Let $A$ be a symmetric matrix over $R$. Then, there is a matrix $B$ such that $A=BB^T$.
\end{proposition}
\begin{proof}
    By Lemma~\ref{squaresum}, if $-1\notin(R^\times)^2$, then there exist $a, b\in R$ such that $-1=a^2+b^2$. If $-1=c^2$ for some $c\in R$, then let $a=c$ and $b=0$. Define
    \[
    X=\frac{1}{2}(A+I)\quad\text{and}\quad Y=\frac{1}{2}(A-I).
    \]
    Let $B=[X~|~aY~|~bY]$. Then we have
    \[
    BB^T=XX^T+(a^2+b^2)YY^T=XX^T-YY^T=A.
    \]
\end{proof}
For a $k\times k$ symmetric matrix $A$ over $R$, regardless of the characteristic of $R$, define $\nu(A)$ by
\[
\nu(A)=\min\{m\in \mathbb{Z}_{\ge0}~|~A=BB^T,\, B\in M_{k\times m}(R)\},
\]
if such a matrix $B$ exists. If no such matrix $B$ exists, we define $\nu(A)=\infty$. Also, we adopt the convention that $BB^T=\mathcal{O}_{k\times k}$ when $B$ is a $k\times 0$ matrix. By Proposition~\ref{simpledecomposition}, $\nu(A)<\infty$ for every symmetric matrix $A$ over $R$ if the characteristic of $R$ is odd.

\begin{proposition}\label{congnu}
For symmetric matrices $A, A'$ over $R$, regardless of the characteristic of $R$, $\nu(A)=\nu(A')$ if $A$ and $A'$ are congruent. Moreover, $\nu(A)=\nu(A\oplus \mathcal{O})$ for a zero matrix $\mathcal{O}$.
\end{proposition}
\begin{proof}
    Since it is straightforward when $\nu(A)=\infty$, we assume that $\nu(A)=m$. Then, there is a matrix $B$ of $m$ columns such that $A=BB^T$. Let $P$ be an invertible matrix over $R$ such that $A'=PAP^T$ and let $B'=PB$. Then
    \[
    A'=PAP^T=PBB^TP^T=B'B'^T.
    \]
    It follows that $\nu(A')\le \nu(A)$. Similarly, we obtain $\nu(A)\le \nu(A')$ from the identity $A=P^{-1}A'(P^{-1})^T$. This proves the first assertion.

    For the second assertion, let $A=BB^T$. By appending zero rows to $B$, we obtain a matrix $B'$ such that $A\oplus \mathcal{O}=B'B'^T$. Conversely, from a factorization of $A\oplus \mathcal{O}$, by retaining only the rows corresponding to $A$, we obtain a factorization of $A$. Hence, $\nu(A)=\nu(A\oplus\mathcal{O})$.
\end{proof}

\begin{lemma}\label{uniemb}
    Let $R$ be a finite chain ring of odd characteristic. Let $A$ be an $n\times n$ unimodular symmetric matrix over $R$. Then
    \[
    \nu(A)=\begin{cases}
        n, & \text{if }\det\bar{A}\in (F^\times)^2,\\
        n+1, & \text{if }\det\bar{A}\notin (F^\times)^2.
    \end{cases}
    \]
\end{lemma}
\begin{proof}
    Let $\nu(A)=m$. Then there is a matrix $B$ of $m$ columns over $R$ such that $A=BB^T$. Reducing modulo $(\pi)$, we have
    \begin{equation}\label{eq-lem}
    n=\operatorname{rank}(\bar{A})=\operatorname{rank}(\bar{B}\bar{B}^T)\le \operatorname{rank}(\bar{B})\le m.
    \end{equation}

    We first show that $m=n$ if and only if $\det\bar{A}$ is square. If $m=n$, then $\det\bar{A}=(\det\bar{B})^2\in (F^\times)^2$. Conversely, if $\det\bar{A}$ is square, then by Theorem~\ref{cong-chain-odd} and Lemma~\ref{conglift}, $A\cong I_n$. Therefore, there is an invertible $n\times n$ matrix $P$ over $R$ such that $A=PP^T$. Thus, $\nu(A)=n$.

    Next, assume that $\det\bar{A}$ is non-square. Take $u\in R^\times$ such that $(\det\bar{A})\bar{u}$ is square. Again, by Theorem~\ref{cong-chain-odd} and Lemma~\ref{conglift}, $A\oplus[u]= QQ^T$ for some invertible matrix $Q$ over $R$. Then the first $n$ rows of $Q$ give a factorization of $A$. So $\nu(A)= n+1$.
\end{proof}

\begin{lemma}\label{anisodim}
    Let $V$ be a non-singular bilinear space over a field $F$ of odd characteristic and let $\dim V=n$. Let $a$ be the anisotropic dimension of $V$. For a bilinear space $W$ over $F$, if $V\perp W$ is hyperbolic, then $\dim W\ge a$. The smallest hyperbolic space containing $V$ has dimension $n+a$.
\end{lemma}
\begin{proof}
    Let $b=\dim W$. Since $V\perp W$ is hyperbolic, there is a totally isotropic subspace $T$ of dimension $(n+b)/2$. Let $\varphi:V\perp W\to W$ be the projection map. Then the restriction of $\varphi$ to $T$ has kernel $T\cap V$ and image of dimension at most $b$. Then we have
    \[
    \dim \ker\varphi|_T\ge \dim T-b=\frac{n-b}{2}.
    \]
    Since $T\cap V$ is a totally isotropic subspace of $V$, its dimension is at most the Witt index $(n-a)/2$. Then, it follows that $a\le b=\dim W$. Since $V_a\perp (-V_a)$ is hyperbolic, it follows that $V\perp(-V_a)$ is a hyperbolic space of dimension $n+a$ which contains $V$. This completes the proof.
\end{proof}

\begin{lemma}\label{remperturb}
    Let $\mathcal{D}$ be a complete discrete valuation ring with uniformizer $\omega$ and $\operatorname{char}\mathcal{D}/(\omega)\ne 2$. Let $K=\operatorname{Frac}(\mathcal{D})$. Let $a$ be a nonnegative integer. For a non-singular $r\times r$ symmetric matrix $A$ over $K$, if $\omega^aA^{-1}\in M_r(\mathcal{D})$ where $M_r(\mathcal{D})$ denotes the set of all $r\times r$ matrices over $\mathcal{D}$, then for every symmetric matrix $B$ over $\mathcal{D}$, $A+\omega^{a+1}B=SAS^T$ for some $S\in \mathrm{GL}_r(\mathcal{D})$ where $\mathrm{GL}_r(D)$ is the general linear group of degree $r$ over $\mathcal{D}$.
\end{lemma}
\begin{proof}
Define $X=\omega^{a+1}A^{-1}B$. By hypothesis, $X\in\omega M_r(\mathcal D)$. Let $f(t)$ be a formal power series over $\mathbb{Z}[1/2]$ given as
\[
f(t)=1+\sum_{n\ge1}c_nt^n
\]
where the coefficients are given recursively by $c_1=1/2$ and
\[
c_n=-\frac12\sum_{i=1}^{n-1}c_ic_{n-i}
\]
for $n\ge 2$. Then we have
\[
f(t)^2=1+2c_1t+\sum_{j\ge 2}\left(2c_j+\sum_{i=1}^{j-1}c_ic_{j-i}\right)t^j=1+t.
\]
Note that $2\in \mathcal{D}^\times$ since $\operatorname{char}\mathcal{D}/(\omega)\ne 2$. For $N\ge 1$, take $S_N$ as the partial sum
\[
S_N=I_r+\sum_{n=1}^Nc_nX^n.
\]
Since $c_nX^n\in \omega^nM_r(\mathcal{D})$, for every $M>N$, we have
\[
S_M-S_N=\sum_{n=N+1}^Mc_nX^n\in \omega^{N+1}M_r(\mathcal{D}).
\]
Therefore, each entry of $S_N$ is a Cauchy sequence, and it converges by the completeness of $\mathcal{D}$. Define
\[
S=\lim_{N\to \infty}S_N=f(X)\in I_r+\omega M_r(\mathcal{D}).
\]
In particular, $S$ is unimodular since $\bar{S}=I_r$ is invertible over the residue field $\mathcal{D}/(\omega)$. Since $A$ and $B$ are symmetric, we have
\[
X^TA=\omega^{a+1}B=AX,
\]
and this implies that $(X^n)^TA=AX^n$, and hence $S^TA=AS$. Therefore,
\[
S^TAS=AS^2=A(I_r+X)=A+\omega^{a+1}B.
\]
By replacing $S$ by $S^T$, we complete the proof.
\end{proof}

Let $\chi:F^\times \to \{1, -1\}$ be the quadratic character defined as
\[
\chi(a)=\begin{cases}
    1, & \text{if }a\in (F^\times)^2,\\
    -1, & \text{if }a\notin (F^\times)^2.
\end{cases}
\]

\begin{theorem}\label{odd-character-main}
    Let $A$ be a symmetric matrix over $R$ with canonical form
    \[
    A\cong\begin{pmatrix}
        S_0 & & & & \\
        & \pi S_1 & & &\\
        & & \ddots & &\\
        & & & \pi^{e-1}S_{e-1} & \\
        & & & & \mathcal{O}
    \end{pmatrix},
    \]
    where each $S_i$ is an $n_i\times n_i$ symmetric unimodular matrix over $R$. Define
    \[
    A_e=\bigoplus_{i:\text{even}}S_i\quad\text{and}\quad A_o=\bigoplus_{i:\text{odd}}S_i.
    \]
    Let
    \[
    r_e=\sum_{i:\text{even}}n_i\quad\text{and}\quad r_o=\sum_{i:\text{odd}}n_i,
    \]
    and $r=r_e+r_o$. Let $a$ be the anisotropic dimension of $\bar{A_o}$. Then $r_o+a$ is even, and
    \[
    \nu(A)=r+\frac{1-\chi(\Delta)}{2}+a
    \]
    where
    \[
    \Delta=(-1)^{(r_o+a)/2}\det\bar{A_e}.
    \]
\end{theorem}
\begin{proof}
By Proposition~\ref{congnu}, we may assume that $A=\bigoplus_{i=0}^{e-1}\pi^iS_i$.

We first show that $\nu(A)\le r+a$ if $\Delta$ is square and $\nu(A)\le r+1+a$ otherwise. Since the anisotropic dimension of $\bar{A_o}$ is $a$, $r_o=2w+a$ for some integer $w$. Therefore, $r_o+a$ is even. By Lemma~\ref{anisodim}, there is an isometric embedding from $\mathcal{B}_F(\bar{A_o})$ to $\mathbb{H}_{h}$ where $h=(r_o+a)/2$, that is, there is a matrix $\bar{P}$ over $F$ such that $\bar{P}K_h\bar{P}^T=\bar{A_o}$. By Lemma~\ref{conglift}, $\bar{P}$ lifts to a matrix $P=[X~|~Y]$ over $R$ satisfying
\[
A_o=PK_hP^T=XY^T+YX^T.
\]
Let $P_\pi=[X~|~\pi Y]$. Then $P_\pi K_hP_\pi^T=\pi A_o$. Define
\[
L_e=\bigoplus_{2j<e}\pi^jI_{n_{2j}}\quad\text{and}\quad L_o=\bigoplus_{2j+1<e}\pi^jI_{n_{2j+1}}.
\]
Then we have
\[
L_eA_eL_e^T=\bigoplus_{2j<e}\pi^{2j}S_{2j},
\]
and
\[
(L_oP_\pi)K_h(L_oP_\pi)^T=L_o(\pi A_o)L_o^T=\bigoplus_{2j+1<e}\pi^{2j+1}S_{2j+1}.
\]
Set $Q=A_e\oplus K_h$ and $T=L_e\oplus L_oP_\pi$. Then we have
\[
(ET)Q(ET)^T=A
\]
for some matrix $E$ corresponding to a row permutation. Note that $Q$ is an $(r+a)\times (r+a)$ unimodular matrix such that
\[
\det \bar{Q}=\det\bar{A_e}\det K_h=(-1)^{h}\det\bar{A_e}=\Delta.
\]
By Lemma~\ref{uniemb}, there exists a matrix $Z$ such that $Q=ZZ^T$, with $r+a$ columns if $\Delta$ is a square and $r+a+1$ columns if $\Delta$ is a non-square. Since
\[
A=(ETZ)(ETZ)^T,
\]
it follows that $\nu(A)\le r+a$ if $\Delta$ is square and $\nu(A)\le r+a+1$ otherwise. 

Next, we show that $\nu(A)\ge r+a$. Suppose that $A=BB^T$ for some matrix $B$ over $R$ of $m$ columns where $m=\nu(A)$. By Remark~\ref{DVRlift}, $R\cong \mathcal{D}/(\omega^e)$ for some complete discrete valuation ring $\mathcal{D}$ with the maximal ideal $(\omega)$. For each $S_i$, take a lift $\tilde{S_i}$ of $S_i$ over $\mathcal{D}$ which is also a unimodular symmetric matrix. Define $\tilde{A}=\bigoplus_{i=0}^{e-1}\omega^i\tilde{S_i}$, $\tilde{A_e}=\bigoplus_{i:\text{even}}\tilde{S_i}$ and $\tilde{A_o}=\bigoplus_{i:\text{odd}}\tilde{S_i}$. Note that for any lift $\tilde{B}$ of $B$ over $\mathcal{D}$,
\[
\tilde{B}\tilde{B}^T=\tilde{A}+\omega^eT
\]
for some symmetric matrix $T$ over $\mathcal{D}$. Since each $\tilde{S_i}$ is unimodular, $\tilde{A}$ is non-singular over $K=\operatorname{Frac}(\mathcal{D})$ and its inverse over $K$ is 
\[
\tilde{A}^{-1}=\bigoplus_{i=0}^{e-1}\omega^{-i}\tilde{S_i}^{-1}.
\]
Therefore, we have $\omega^{e-1}\tilde{A}^{-1}\in M_d(\mathcal{D})$ where $d=r$. Then, by Lemma~\ref{remperturb}, $\tilde{B}\tilde{B}^T\cong\tilde{A}$ over $\mathcal{D}$. Note that $\tilde{B}\tilde{B}^T$ is non-singular over $K$. Let $U$ be a subspace of $\mathcal{B}_K(I_m)$ spanned by the rows of $\tilde{B}$. For any $\mathbf{u}\tilde{B}\in U\cap U^\perp$, $\mathbf{u}\tilde{B}\tilde{B}^T=\mathbf{0}$. Since $\tilde{B}\tilde{B}^T$ is non-singular, this implies that $U$ is a non-singular subspace of $\mathcal{B}_K(I_m)$. For $\mathbf{z}\in K^m$, let $\mathbf{z}'=\mathbf{z}\tilde{B}^T(\tilde{B}\tilde{B}^T)^{-1}\tilde{B}\in U$. Since
\[
(\mathbf{z}-\mathbf{z}')\tilde{B}^T=\mathbf{0},
\]
$\mathbf{z}-\mathbf{z}'\in U^\perp$. Hence every vector $\mathbf{z}\in K^m$ can be written as the sum of a vector $\mathbf{z}'\in U$ and a vector $\mathbf{z}-\mathbf{z}'\in U^\perp$. Therefore, $\mathcal{B}_K(I_m)=U\perp U^\perp$, and since $\dim U=r$, we have $m\ge r$. Let $A_c$ be the Gram matrix of a basis of $U^\perp$. For each $0\le i<e$, let $Q_i=\omega^{-\lfloor i/2\rfloor}I_{n_i}$ and define an $m\times m$ matrix
\[
Q=\left(\bigoplus_{i=0}^{e-1}Q_i\right)\oplus I_c
\]
for an identity matrix $I_c$ of appropriate size. Using $Q$, we have the following congruence relation:
\begin{equation}\label{eqcong}
I_m\cong \tilde{B}\tilde{B}^T\oplus A_c\cong Q(\tilde{A}\oplus A_c)Q^T\cong \tilde{A_e}\oplus\omega\tilde{A_o}\oplus A_c
\end{equation}
over $K$. By Lemma~\ref{residuehyper}, $A_c\cong A_c'\oplus \omega A_c''$ over $K$ for some unimodular symmetric matrices $A_c', A_c''$ over $\mathcal{D}$. Since
\[
I_m\oplus -I_m\cong (\tilde{A}_e\oplus A_c'\oplus -I_m)\oplus\omega(\tilde{A_o}\oplus A_c'')
\]
is hyperbolic over $K$, by Lemma~\ref{residuehyper}, $\bar{A_o}\oplus \bar{A_c''}$ is hyperbolic over $F$. Then, by Lemma~\ref{anisodim}, $\operatorname{rank} \bar{A_c''}\ge a$. Since $A_c''$ is unimodular, we have $\operatorname{rank} A_c''=\operatorname{rank} \bar{A_c''}\ge a$. This gives
\begin{equation}\label{eq-main}
m=\operatorname{rank} I_m=\operatorname{rank}\tilde{A}+\operatorname{rank} A_c\ge r+a.
\end{equation}

Finally, we show that if $\nu(A)=r+a$, then $\Delta$ is square. Assume that $\nu(A)=r+a$. Then equality must hold in~\eqref{eq-main}, and hence $\operatorname{rank}(A_c)=a$. So, $A_c'$ is empty and $\operatorname{rank}A_c''=a$. Since $\bar{A_o}\oplus\bar{A_c''}$ is hyperbolic, we have $\bar{A_o}\oplus\bar{A_c''}\cong K_h$ where $h=(r_o+a)/2$. By Lemma~\ref{conglift}, this gives the congruence relation $\tilde{A_o}\oplus A_c''\cong K_h$ over $\mathcal{D}$. Define
\[
S=I_{r_e}\oplus \begin{pmatrix}
    \omega^{-1}I_h & \mathcal{O}\\
    \mathcal{O} & I_h
\end{pmatrix}.
\]
From~\eqref{eqcong}, we have
\[
I_m \cong \tilde{A_e}\oplus\omega K_h\cong S(\tilde{A_e}\oplus \omega K_h)S^T= \tilde{A_e}\oplus K_h.
\]
Since the congruence preserves the square class of the determinant, it follows that $d=\det(\tilde{A_e}\oplus K_h)$ is a square in $K$. Since $d$ is a unit in $\mathcal{D}$ and $d=x^2$ for some $x\in K$, we have
\[
0=\operatorname{val}_K(d)=\operatorname{val}_K(x^2)=2\operatorname{val}_K(x).
\]
where $\operatorname{val}_K$ is the valuation on $K$ defined in Equation~\ref{eq-DVR}. Since $\operatorname{val}_K(x)=0$, $x$ is also a unit in $\mathcal{D}$. Therefore $\Delta=\bar{d}=\bar{x}^2\in (F^\times)^2$. This completes the proof.
\end{proof}

\begin{example}
In this example, we provide examples for all cases of Theorem~\ref{odd-character-main}. Here, $R=\mathbb{Z}_9$ and $F=\mathbb{Z}_9/(3)\cong\mathbb{F}_3$.
\begin{enumerate}
\item[(i)] Let
\[
A=\begin{pmatrix}
    2 & 0 & 0\\
    0 & 3 & 0\\
    0 & 0 & 6
\end{pmatrix}.
\]
Then $a$ is the anisotropic dimension of $\begin{pmatrix} 1 & 0\\0 & 2\end{pmatrix}$ over $F$, which is $0$ since
\[
\begin{pmatrix}
    1 & 1\\
    2 & 1
\end{pmatrix}
\begin{pmatrix} 1 & 0\\0 & 2\end{pmatrix}
\begin{pmatrix}
    1 & 2\\
    1 & 1
\end{pmatrix}=
\begin{pmatrix}
    0 & 1\\
    1 & 0
\end{pmatrix},
\]
and
\[
\Delta=(-1)^{(r_o+a)/2}\det\bar{A}_e=(-1)\det[2]=1.
\]
Therefore, $\nu(A)=r+(1-\chi(\Delta))/2+a=3$. Indeed,
\[
A=\begin{pmatrix}
    2 & 0 & 0\\
    0 & 3 & 0\\
    0 & 0 & 6
\end{pmatrix}=\begin{pmatrix}
    1 & 1 & 0\\
    1 & 8 & 1\\
    1 & 8 & 7
\end{pmatrix}\begin{pmatrix}
    1 & 1 & 0\\
    1 & 8 & 1\\
    1 & 8 & 7
\end{pmatrix}^T.
\]
\item[(ii)] Let
\[
A=\begin{pmatrix}
    1 & 0 & 0\\
    0 & 3 & 0\\
    0 & 0 & 6
\end{pmatrix}.
\]
As in the previous case, $a=0$, and
\[
\Delta=(-1)^{(r_o+a)/2}\det\bar{A}_e=(-1)\det[1]=2.
\]
Therefore, $\nu(A)=r+(1-\chi(\Delta))/2+a=3+1=4$, and
\[
A=\begin{pmatrix}
    1 & 0 & 0\\
    0 & 3 & 0\\
    0 & 0 & 6
\end{pmatrix}=\begin{pmatrix}
    1 & 0 & 0 & 0\\
    0 & 1 & 1 & 1\\
    0 & 1 & 1 & -2
\end{pmatrix}\begin{pmatrix}
    1 & 0 & 0 & 0\\
    0 & 1 & 1 & 1\\
    0 & 1 & 1 & -2
\end{pmatrix}^T.
\]
\item[(iii)] Let
\[
A=\begin{pmatrix}
    2 & 0\\0 & 3
\end{pmatrix}.
\]
Then $a$ is the anisotropic dimension of $[1]$, which is $1$, and
\[
\Delta=(-1)\det[2]=1.
\]
Therefore, $\nu(A)=r+(1-\chi(\Delta))/2+a=2+1=3$, and
\[
A=\begin{pmatrix}
    2 & 0\\0 & 3
\end{pmatrix}=\begin{pmatrix}
    1 & 1 & 0\\
    1 & -1 & 1
\end{pmatrix}\begin{pmatrix}
    1 & 1 & 0\\
    1 & -1 & 1
\end{pmatrix}^T.
\]
\item[(iv)] Let
\[
A=\begin{pmatrix}
    1 & 0\\0 & 3
\end{pmatrix}.
\]
Then $a=1$, and
\[
\Delta=(-1)\det[1]=2.
\]
Therefore, $\nu(A)=r+(1-\chi(\Delta))/2+a=2+1+1=4$, and
\[
A=\begin{pmatrix}
    1 & 0\\0 & 3
\end{pmatrix}=\begin{pmatrix}
    1 & 0 & 0 & 0\\
    0 & 1 & 1 & 1
\end{pmatrix}\begin{pmatrix}
    1 & 0 & 0 & 0\\
    0 & 1 & 1 & 1
\end{pmatrix}^T.
\]
\item[(v)] Let
\[
A=\begin{pmatrix}
    1 & 0 & 0\\
    0 & 3 & 0\\
    0 & 0 & 3
\end{pmatrix}.
\]
Then $a$ is the anisotropic dimension of $\begin{pmatrix} 1 & 0\\0 & 1\end{pmatrix}=I_2$ over $F$, which is $2$,
and
\[
\Delta=(-1)^{(r_o+a)/2}\det\bar{A}_e=\det[1]=1.
\]
Therefore, $\nu(A)=r+(1-\chi(\Delta))/2+a=3+2=5$. Indeed,
\[
A=\begin{pmatrix}
    1 & 0 & 0\\
    0 & 3 & 0\\
    0 & 0 & 3
\end{pmatrix}=\begin{pmatrix}
    1 & 0 & 0 & 0 & 0\\
    0 & 1 & 1 & 1 & 0\\
    0 & 1 & -1 & 0 & 1
\end{pmatrix}\begin{pmatrix}
    1 & 0 & 0 & 0 & 0\\
    0 & 1 & 1 & 1 & 0\\
    0 & 1 & -1 & 0 & 1
\end{pmatrix}^T.
\]
\item[(vi)] Let
\[
A=\begin{pmatrix}
    2 & 0 & 0\\
    0 & 3 & 0\\
    0 & 0 & 3
\end{pmatrix}.
\]
Then $a$ is the anisotropic dimension of $\begin{pmatrix} 1 & 0\\0 & 1\end{pmatrix}=I_2$ over $F$, which is $2$,
and
\[
\Delta=(-1)^{(r_o+a)/2}\det\bar{A}_e=\det[2]=2.
\]
Therefore, $\nu(A)=r+(1-\chi(\Delta))/2+a=3+1+2=6$, and
\[
A=\begin{pmatrix}
    1 & 0 & 0\\
    0 & 3 & 0\\
    0 & 0 & 3
\end{pmatrix}=\begin{pmatrix}
    1 & 1 & 0 & 0 & 0 & 0\\
    0 & 0 &  1 & 1 & 1 & 0\\
    0 & 0 & 1 & -1 & 0 & 1
\end{pmatrix}\begin{pmatrix}
    1 & 1 & 0 & 0 & 0 & 0\\
    0 & 0 &  1 & 1 & 1 & 0\\
    0 & 0 & 1 & -1 & 0 & 1
\end{pmatrix}^T.
\]
\end{enumerate}
\end{example}

We obtain \cite[Theorem 4.3]{AK-arXiv2} as a corollary of Theorem~\ref{odd-character-main}.
\begin{corollary}
    Let $R=\mathbb{F}_q[u]/(u^2)$ where $q$ is odd. For a symmetric matrix $A$ over $R$,
    \[
    A\cong PAP^T=\begin{pmatrix}
        S_0 & & \\ & uS_1 &\\& & \mathcal{O}
    \end{pmatrix}
    \]
    for some invertible matrix $P$, and unimodular matrices $S_0$ and $S_1$ over $R$. Let $r=\operatorname{rank}(\bar{S_0})$, and
    \[
    m=\min\{t\in \mathbb{Z}_{\ge 0}~|~\bar{S_1}=XK_tX^T\mbox{ for some }X\mbox{ over }\mathbb{F}_q\}.
    \]
    Then
    \[
    \nu(A)=\begin{cases}
        r+2m, & \text{if }(-1)^{m}\det(\bar{S_0})\in (\mathbb{F}_q^\times)^2,\\
        r+2m+1, & \text{if }(-1)^{m}\det(\bar{S_0})\notin (\mathbb{F}_q^\times)^2.
    \end{cases}
    \]
\end{corollary}
\begin{proof}
    Let $s=\operatorname{rank}(\bar{S_1})$, and let $\Delta=(-1)^{(s+a)/2}\det(\bar{S_0})$ where $a$ is the anisotropic dimension of $\bar{S_1}$. We first show that $m=(s+a)/2$. By Theorem~\ref{Witt}, we write
    \[
    \mathcal{B}_{\mathbb{F}_q}(\bar{S_1})\cong \mathbb{H}_w\perp W_a,
    \]
    where $\mathbb{H}_w$ is a hyperbolic space of dimension $2w$, $W_a$ is anisotropic of dimension $a$ and $s=2w+a$. Then, by Lemma~\ref{anisodim}, we have
    \[
    \mathcal{B}_{\mathbb{F}_q}(\bar{S_1})\oplus (-W_a)\cong \mathbb{H}_{w+a}\cong\mathcal{B}_{\mathbb{F}_q}(K_{w+a}).
    \]
    This gives $\bar{S_1}=QK_{w+a}Q^T$ for some matrix $Q$ over $\mathbb{F}_q$. It follows that $m\le w+a=(s+a)/2$. Also, since there is an isometric embedding from $\mathcal{B}_{\mathbb{F}_q}(\bar{S_1})$ to $\mathbb{H}_m$, we have
    \[
    \mathbb{H}_m=\mathcal{B}_{\mathbb{F}_q}(\bar{S_1})\perp\mathcal{B}_{\mathbb{F}_q}(\bar{S_1})^\perp.
    \]
    Therefore, by Lemma~\ref{anisodim}, we have
    \[
    2m=s+\dim (\mathcal{B}_{\mathbb{F}_q}(\bar{S_1})^\perp)\ge s+a.
    \]
    It follows that $m=(s+a)/2$. By Theorem~\ref{odd-character-main}, we obtain $\Delta=(-1)^{m}\det(\bar{S_0})$ and
    \[
    \nu(A)=\begin{cases}
        r+s+a =r+2m, & \text{if }\Delta\in (\mathbb{F}_q^\times)^2,\\
        r+s+a+1 =r+2m+1, & \text{if }\Delta\notin (\mathbb{F}_q^\times)^2.
    \end{cases}
    \]
\end{proof}

\section{Minimal factorization over finite chain rings of even characteristic}
In this section, we assume that $R$ is a finite chain ring of even characteristic. Thus $\operatorname{char}R=2^s$ for some $s\ge 1$. As in the odd characteristic case, we write $F=R/(\pi)$, where $(\pi)$ is the maximal ideal of $R$ with nilpotency index $e$.

Let $A$ be a symmetric matrix over $R$. Then there are invertible matrices $S$ and $T$ such that
\[
SAT=\begin{pmatrix}
    \alpha_1 & 0 & \cdots & 0 & \mathbf{0} \\
    0 & \alpha_2 & \cdots & 0 & \mathbf{0} \\
    \vdots & \vdots & \ddots & \vdots &\vdots \\
    0 & 0 & \cdots & \alpha_d & \mathbf{0}\\
    \mathbf{0}^T & \mathbf{0}^T & \cdots & \mathbf{0}^T & \mathcal{O}
\end{pmatrix}
\]
such that $\alpha_i~|~\alpha_{i+1}$ for all $1\le i< d$. This diagonal matrix is called the \textit{Smith normal form} of $A$. The elements $\alpha_1,\ldots,\alpha_d$ are unique up to the multiplication by units of $R$ and are called the \textit{invariant factors} of $A$. We denote the number of invariant factors of $A$ by $d(A)$. Note that each $\alpha_i$ can be expressed as $\alpha_i=u_i\pi^{j_i}$ for some unit $u_i\in R$ and integers $0\le j_1\le\cdots\le j_d<e$. It is known that the number of nonzero invariant factors of $A$ is equal to the inner rank of $A$, that is, the smallest $r$ for which $A=BC$ with $B$ having $r$ columns. It follows immediately that 
\begin{equation}\label{nu-inv-fac}
d(A)\le \nu(A).
\end{equation}

\begin{lemma}[\cite{C-2006,C-1985}]\label{lemma-num-inv-factor}
    For matrices $A$ and $B$ over $R$, the following hold.
    \begin{enumerate}
    \item $d(AB)\le \min\{d(A), d(B)\}$,
    \item $d(A+B)\le d(A)+d(B)$.
    \end{enumerate}
\end{lemma}

\begin{proposition}
    Let $A$ be a symmetric matrix over $R$ whose canonical form is given as
    \[
    A\cong\begin{pmatrix}
        S_0 & & & & \\
        & \pi S_1 & & &\\
        & & \ddots & &\\
        & & & \pi^{e-1}S_{e-1} & \\
        & & & & \mathcal{O}
    \end{pmatrix},
    \]
    where each $S_i$ is an $n_i\times n_i$ symmetric unimodular matrix over $R$. Then
    \[
    d(A)=d(S_0\oplus\pi S_1\oplus\cdots\oplus\pi^{e-1}S_{e-1})=\sum_in_i.
    \]
\end{proposition}
\begin{proof}
    Let $D$ be the Smith normal form of $A'=S_0\oplus\cdots\oplus\pi^{e-1}S_{e-1}$. Then, there are invertible matrices $S, T$ over $R$ such that $D=SA'T$. Then we have
    \[
    (S\oplus I)(A'\oplus\mathcal{O})(T\oplus I)=D\oplus\mathcal{O}.
    \]
    Therefore, the Smith normal form of $A$ is $D\oplus\mathcal{O}$, and hence $d(A)=d(A')$.

    Next, we show that $d(A')=\sum_in_i$. Note that
    \[
    A'(S_0^{-1}\oplus S_1^{-1}\oplus \cdots\oplus S_{e-1}^{-1})=I_{n_0}\oplus \pi I_{n_1}\oplus\cdots\oplus\pi^{e-1}I_{n_{e-1}},
    \]
    which is the Smith normal form of $A'$. Thus, we immediately obtain $d(A')=\sum_in_i$.
\end{proof}

Let
\[
H=\begin{pmatrix}0&1\\1&0\end{pmatrix},
\]
and denote by $H^r$ the direct sum of $r$ copies of $H$, that is,
\[
    H^r=
    \underbrace{
    H\oplus\cdots\oplus H}_{r\text{ copies}}.
\]
\begin{lemma}\label{lemma-alternating-inv-factor}
    Let $A$ be an alternating matrix over $R$, that is, $A$ is a symmetric matrix with zero diagonal. Assume that the characteristic of $R$ is two. Then
    \[
    A\cong \begin{pmatrix}
        \pi^{b_1}H & & & &\\
        & \pi^{b_2}H & & &\\
        & & \ddots & & \\
        & & & \pi^{b_r}H &\\
        & & & & \mathcal{O}
    \end{pmatrix},
    \]
    where $0\le b_1\le \cdots \le b_r<e$ and $r=d(A)/2$. In particular,
    \[
    d(A)=\min\{2t~|~A=XH^tX^T\text{ for some matrix }X\text{ over }R\}.
    \]
\end{lemma}
\begin{proof}
    If $A=\mathcal{O}$, then the result is trivial. Assume that $A\ne \mathcal{O}$. Let $b$ be the smallest integer such that there is an entry of $A$ which belongs to $(\pi^b)\backslash(\pi^{b+1})$. By suitably permuting the rows and corresponding columns simultaneously and multiplying a suitable row and the corresponding column by a unit, we may assume that
    \[
    A\cong \begin{pmatrix}
        \begin{matrix}
    0 & \pi^b\\
    \pi^b & 0
    \end{matrix} & B\\B^T & C
    \end{pmatrix}
    \]
    where every entry of $B$ and $C$ is in $(\pi^b)$. Take a matrix $B'$ such that $B=\pi^bB'$. Since $HH=I$, if we define $B_0=HB'$, then we can write $B=\pi^bHB_0$. Let
    \[
    P=\begin{pmatrix}
        I_2 & \mathcal{O}\\B_0^T & I_{n-2}
    \end{pmatrix}.
    \]
    Then $P$ is invertible, and we have
    \[
    PAP^T=\begin{pmatrix}
        \pi^bH & \mathcal{O}\\
        \mathcal{O} & C+\pi^bB_0^THB_0
    \end{pmatrix}.
    \]
    Since any matrix congruent to an alternating matrix is also alternating over $R$ with characteristic two, $C+\pi^bB_0^THB_0$ is alternating. By induction on the size of $A$, we conclude that
    \begin{equation}\label{eq-cong}
     A\cong \begin{pmatrix}
        \pi^{b_1}H & & & &\\
        & \pi^{b_2}H & & &\\
        & & \ddots & & \\
        & & & \pi^{b_r}H &\\
        & & & & \mathcal{O}
    \end{pmatrix},
    \end{equation}
    for some $0\le b_1\le \cdots \le b_r<e$. Note that each block $\pi^{b_i}H$ has Smith normal form $\pi^{b_i}I_2$. Consequently, the Smith normal form of $A$ has exactly $2r$ invariant factors, that is, $d(A)=2r$.

    Next, we show that 
    \[
    d(A)=\min\{2t~|~A=XH^tX^T\text{ for some matrix }X\text{ over }R\}.
    \]
    Define
    \[
    X_i=\begin{pmatrix}
        \pi^{b_i} & 0\\0 & 1
    \end{pmatrix},
    \]
    and let
    \[
    X=\begin{pmatrix}
        X_1 & & & &\\
        & X_2 & & &\\
        & & \ddots & &\\
        & & & X_r &\\
        & & & & \mathcal{O}
    \end{pmatrix}.
    \]
    Then, by equation~\ref{eq-cong}, we have
    \[
    A\cong \begin{pmatrix}
        \pi^{b_1}H & & & &\\
        & \pi^{b_2}H & & &\\
        & & \ddots & & \\
        & & & \pi^{b_r}H &\\
        & & & & \mathcal{O}
    \end{pmatrix}=XH^rX^T.
    \]
    Therefore, we have
    \[
    \min\{2t~|~A=XH^tX^T\text{ for some matrix }X\text{ over }R\}\le 2r=d(A).
    \]
    Conversely, let $t\ge 1$ be any integer such that there is a matrix $X$ over $R$ satisfying $A=XH^tX^T$. By Lemma~\ref{lemma-num-inv-factor}, we have
    \[
    2r=d(A)\le d(H^t)=2t.
    \]
    
    This completes the proof.
    
\end{proof}

\begin{remark}\label{remark-cong-alt}
    Assume that the characteristic of $R$ is two. Define
    \[
    P=\begin{pmatrix}
        1 & 1 & 1\\
        1 & 1 & 0\\
        1 & 0 & 1
    \end{pmatrix}\quad\text{and}\quad Q=\begin{pmatrix}
        1 & 0\\1 & 1
    \end{pmatrix}.
    \]
    Then we have
    \[
    PI_3P^T=\begin{pmatrix}
        1 & 0 & 0\\
        0 & 0 & 1\\
        0 & 1 & 0
    \end{pmatrix}=[1]\oplus H\quad\text{and}\quad QI_2Q^T=\begin{pmatrix}
        1 & 1\\1 & 0
    \end{pmatrix}.
    \]
    For $r\ge 0$, assume that $I_{2r+1}\cong[1]\oplus H^r$. Then we have
    \[
    I_{2r+3}\cong [1]\oplus H^r\oplus I_2\cong [1]\oplus H\oplus H^r=[1]\oplus H^{r+1}.
    \]
    Therefore,
    \[
    I_{2r+1}\cong[1]\oplus H^r
    \]
    for every $r\ge 1$. This also implies that
    \[
    I_{2r}=I_{2r-1}\oplus [1]\cong [1]\oplus H^{r-1}\oplus [1]\cong \begin{pmatrix}
        1 & 1\\1 & 0
    \end{pmatrix}\oplus H^{r-1}
    \]
    for every $r\ge 1$.
\end{remark}

Since the characteristic of $R$ is even, $2$ is not a unit in $R$, and therefore $R\ne 2R$, where $2R$ is the ideal generated by $2$. If the characteristic of $R$ is two, then $2R=\{0\}$, and $R/2R=R$.

\begin{proposition}\label{prop-fac-exist}
    Let $A$ be a symmetric matrix over $R$. Then $\nu(A)<\infty$ if and only if every diagonal entry of $A$ is square in $R/2R$.
\end{proposition}
\begin{proof}
    For a matrix $A$ over $R$, denote reduction modulo $2R$ by $\bar{A}$. Let $A=BB^T$ for some matrix $B$ over $R$. Then
    \[
    \bar{A}_{ii}=\sum_j\bar{B}_{ij}^2=\left(\sum_j\bar{B}_{ij}\right)^2.
    \]
    Therefore, every diagonal entry of $A$ is square in $R/2R$.

    Conversely, suppose that each $\bar A_{ii}$ is a square. We first show that for $r\in R$, if $\bar{r}$ is square, then $r$ is a sum of squares in $R$. Write $r=x^2+2y$. Then
    \begin{align*}
    r&=x^2+(1+y)^2-1-y^2\\
    &=x^2+(1+y)^2+(n-1)(1+y^2)
    \end{align*}
    where $n=\operatorname{char}R$. Therefore, $r$ is a sum of squares in $R$, and so is each $A_{ii}$.
    
    For each $i<j$, let $v_{ij}=e_i+A_{ij}e_j$, where \(e_i\) is the \(i\)-th standard column vector. Then the matrix
    \[
    D=A-\sum_{i<j}v_{ij}v_{ij}^T
    \]
    is diagonal. Since each diagonal entry of $\bar{D}$ is a sum of squares, $\bar{D}_{ii}$ is square for each $i$. Therefore, $D_{ii}$ is also a sum of squares in $R$. Write $D_{ii}=\sum_kz_{ik}^2$. It follows that
    \[
    A=\sum_{i<j}v_{ij}v_{ij}^T+D=\sum_{i<j}v_{ij}v_{ij}^T
    +\sum_{i,k}(z_{ik}e_i)(z_{ik}e_i)^T.
    \]
    Taking these vectors as the columns of $B$ gives $A=BB^T$.
\end{proof}

For an $n\times n$ matrix over $R$, we denote
\[
\boldsymbol{\operatorname{im}}A=\{A\mathbf{x}~|~\mathbf{x}\in R^n\}.
\]
\begin{lemma}\label{lem-obs}
    Let the characteristic of $R$ be two, and let $A$ be an alternating $n\times n$ matrix over $R$ such that $d(A)=n>0$. For a vector $\mathbf{u}\in R^n$, $\mathbf{u}\notin \pi\boldsymbol{\operatorname{im}}A$ if and only if there is $\mathbf{v}\in R^n$ such that $d(A+\mathbf{u}\mathbf{v}^T+\mathbf{v}\mathbf{u}^T)\le n-2$.
\end{lemma}
\begin{proof}
    We first show that if there is $\mathbf{v}\in R^n$ such that $d(A+\mathbf{u}\mathbf{v}^T+\mathbf{v}\mathbf{u}^T)\le n-2$, then $\mathbf{u}\notin \pi\boldsymbol{\operatorname{im}}A$. Suppose on the contrary that $\mathbf{u}\in \pi\boldsymbol{\operatorname{im}}A$. Write $\mathbf{u}=A\mathbf{u}_0$ for some $\mathbf{u}_0\in \pi R^n$. Take any vector $\mathbf{v}\in R^n$, and let $P=I+\mathbf{v}\mathbf{u}_0^T$. Since $\det P=1+\mathbf{u}_0^T\mathbf{v}$ and $\mathbf{u}_0\in \pi R^n$, we have $\det P\equiv1\pmod\pi$. Note that
    \[
    PAP^T=A+A(\mathbf{v}\mathbf{u}_0^T)^T+(\mathbf{v}\mathbf{u}_0^T)A+(\mathbf{v}\mathbf{u}_0^T)A(\mathbf{v}\mathbf{u}_0^T)^T=A+\mathbf{u}\mathbf{v}^T+\mathbf{v}\mathbf{u}^T
    \]
    where the last equality follows from the fact that $A$ is alternating. Since the number of invariant factors is preserved under congruence, we have
    \[
    d(A+\mathbf{u}\mathbf{v}^T+\mathbf{v}\mathbf{u}^T)=d(A)=n>n-2.
    \]

    Next, we prove the converse. By Lemma~\ref{lemma-alternating-inv-factor}, we may assume that
\[
A=\pi^{b_1}H\oplus\cdots\oplus\pi^{b_{n/2}}H,
\]
where $0\le b_1\le\cdots\le b_{n/2}<e$. Since $\mathbf{u}=(u_1, \ldots, u_n)\notin\pi\boldsymbol{\operatorname{im}}A$, there is an index $i$ such that either $u_{2i-1}$ or $u_{2i}$ does not belong to $(\pi^{b_i+1})$. Without loss of generality, we may assume that $u_{2i-1}\notin(\pi^{b_i+1})$. Then $u_{2i-1}=a\pi^t$ for some unit $a\in R$ and $0\le t\le b_i$. Take $\mathbf{v}=(v_1, \ldots, v_n)\in R^n$ such that $v_{2i}=-a^{-1}\pi^{b_i-t}$ and all other entries are zero. Then the $(2i-1)$-st row and column of $A+\mathbf{u}\mathbf{v}^T+\mathbf{v}\mathbf{u}^T$ are zero. Then, we have
\[
d(A+\mathbf{u}\mathbf{v}^T+\mathbf{v}\mathbf{u}^T)\le n-1.
\]
Since $A+\mathbf{u}\mathbf{v}^T+\mathbf{v}\mathbf{u}^T$ is alternating, its number of invariant factors is even by Lemma~\ref{lemma-alternating-inv-factor}. Therefore, we conclude
\[
d(A+\mathbf{u}\mathbf{v}^T+\mathbf{v}\mathbf{u}^T)\le n-2.
\]
\end{proof}

\begin{lemma}\label{lem-obs-2}
    For a symmetric $n\times n$ matrix $A$ over $R$ and a column vector $\mathbf{s}\in R^n$, let $A'=A+\mathbf{s}\mathbf{s}^T$. Then $\mathbf{s}\in \pi\boldsymbol{\operatorname{im}}A$ if and only if $\mathbf{s}\in \pi\boldsymbol{\operatorname{im}}A'$.
\end{lemma}
\begin{proof}
    If $\mathbf{s}=A\mathbf{x}$ for some $\mathbf{x}\in \pi R^n$, then $A'\mathbf{x}=\mathbf{s}(1+\mathbf{s}^T\mathbf{x})$. Since $\mathbf{x}\in \pi R^n$, $1+\mathbf{s}^T\mathbf{x}$ is a unit in $R$. Therefore,
    \[
    \mathbf{s}=A'\mathbf{x}(1+\mathbf{s}^T\mathbf{x})^{-1}\in \pi\boldsymbol{\operatorname{im}}A'.
    \]

    Conversely, suppose that $\mathbf{s}=A'\mathbf{y}$ for some $\mathbf{y}\in\pi R^n$. Since $A=A'-\mathbf{s}\mathbf{s}^T$, we have $A\mathbf{y}=\mathbf{s}(1-\mathbf{s}^T\mathbf{y})$. Since $\mathbf{s}^T\mathbf{y}\in (\pi)$, $1-\mathbf{s}^T\mathbf{y}$ is a unit in $R$, and therefore,
    \[
    \mathbf{s}=A\mathbf{y}(1-\mathbf{s}^T\mathbf{y})^{-1}\in \pi\boldsymbol{\operatorname{im}}A.
    \]
\end{proof}

\begin{lemma}\label{lem-inv-mat-fac}
    Let the characteristic of $R$ be two. Let $A$ be a nonempty symmetric matrix over $R$ given as
    \[
    A=\begin{pmatrix}
        S_0 & & &\\
        & \pi S_1 & &\\
        & & \ddots &\\
        & & & \pi^{e-1}S_{e-1}\\
    \end{pmatrix},
    \]
    where each $S_i$ is an $n_i\times n_i$ symmetric unimodular matrix over $R$. Assume that every diagonal entry of $A$ is a square in $R$. Define
    \[
    r=\sum_{i}n_i.
    \]
    If $r$ is even and there is no vector $\mathbf{s}\in R^r$ such that $s_i^2=A_{ii}$ for all $i$ and $\mathbf{s}\notin \pi\boldsymbol{\operatorname{im}}A$, then $\nu(A)=r+1$. Otherwise, $\nu(A)=r$.
\end{lemma}
\begin{proof}
For a column vector $\mathbf{s}=(s_1, \ldots, s_r)\in R^r$ such that $s_i^2=A_{ii}$, define $A'=A+\mathbf{s}\mathbf{s}^T$. 

Assume that $r$ is odd. Since the characteristic of $R$ is two, $A'$ is alternating and $d(A')$ is even. Then, it follows that $d(A')\le r-1$. Note that $A'=XH^{d(A')/2}X^T$ for some matrix $X$ over $R$. Since
\[
A=[\mathbf{s}~|~X]\left([1]\oplus H^{d(A')/2}\right)[\mathbf{s}~|~X]^T,
\]
we have $\nu(A)\le d(A')+1\le r$. Therefore, $\nu(A)=r$ by equation~\ref{nu-inv-fac}.

Now assume that $r$ is even. By Lemma~\ref{lemma-num-inv-factor}, we have
\[
r=d(A)\le d(A')+d(\mathbf{s}\mathbf{s}^T)\le d(A')+1.
\]
Since $r$ is even and $d(A')\le r$, it follows that $d(A')=r$. Then, by the same argument as in the odd case, we obtain $r\le \nu(A)\le d(A')+1=r+1$.

Next, we show that, for even $r>0$, $\nu(A)=r$ if and only if there is $\mathbf{s}=(s_1,\ldots, s_r)\in R^r$ such that $s_i^2=A_{ii}$ and $\mathbf{s}\notin \pi\boldsymbol{\operatorname{im}}A$. By Remark~\ref{remark-cong-alt}, we have
\[
I_r=Q\left(\begin{pmatrix}
        1 & 1\\1 & 0
    \end{pmatrix}\oplus H^{r/2-1}\right)Q^T
\]
for some invertible matrix $Q$ over $R$. Suppose that $A=BB^T$ for some matrix $B$ of $r$ columns. Define $C=BQ$. Then we have
\[
A=C\left(\begin{pmatrix}
        1 & 1\\1 & 0
    \end{pmatrix}\oplus H^{r/2-1}\right)C^T
\]
Let $\mathbf{s}$ and $\mathbf{t}$ be the first and second columns of $C$, respectively, and $X$ be the matrix obtained by deleting the first two columns of $C$. Then
\[
A=\mathbf{s}\mathbf{s}^T+\mathbf{s}\mathbf{t}^T+\mathbf{t}\mathbf{s}^T+XH^{r/2-1}X^T.
\]
Since every diagonal entry of $\mathbf{s}\mathbf{t}^T+\mathbf{t}\mathbf{s}^T+XH^{r/2-1}X^T$ is $0$, we have $s_i^2=A_{ii}$. Define $K=A+\mathbf{s}\mathbf{s}^T$. Since
\[
d(K+\mathbf{s}\mathbf{t}^T+\mathbf{t}\mathbf{s}^T)=d(XH^{r/2-1}X^T)\le d(H^{r/2-1})=r-2,
\]
by Lemma~\ref{lem-obs} and Lemma~\ref{lem-obs-2},  $\mathbf{s}\notin\pi\boldsymbol{\operatorname{im}}A$.

Conversely, assume that there is $\mathbf{u}=(u_1, \ldots, u_r)\in R^r$ such that $u_i^2=A_{ii}$ and $\mathbf{u}\notin \pi\boldsymbol{\operatorname{im}}A$. Again, define $L=A+\mathbf{u}\mathbf{u}^T$. Then, by Lemma~\ref{lem-obs} and Lemma~\ref{lem-obs-2}, we have
\[
d(L+\mathbf{u}\mathbf{v}^T+\mathbf{v}\mathbf{u}^T)\le r-2
\]
for some vector $\mathbf{v}\in R^r$. Since $L+\mathbf{u}\mathbf{v}^T+\mathbf{v}\mathbf{u}^T$ is alternating, we have
\[
A=L+\mathbf{u}\mathbf{u}^T=\mathbf{u}\mathbf{u}^T+\mathbf{u}\mathbf{v}^T+\mathbf{v}\mathbf{u}^T+XH^{r/2-1}X^T
\]
for some matrix $X$ over $R$. This gives
\[
A=[\mathbf{u}~|~\mathbf{v}~|~X]\left(\begin{pmatrix}
        1 & 1\\1 & 0
    \end{pmatrix}\oplus H^{r/2-1}\right)[\mathbf{u}~|~\mathbf{v}~|~X]^T.
\]
This implies that $\nu(A)=r$. 

Therefore, $\nu(A)=r+1$ if and only if $r$ is even, and there is no vector $\mathbf{s}\in R^r$ such that $s_i^2=A_{ii}$ for all $i$ and $\mathbf{s}\notin \pi\boldsymbol{\operatorname{im}}A$. 
\end{proof}

\begin{theorem}\label{two-character-main}
    Let the characteristic of $R$ be two. Let $A$ be a nonempty symmetric matrix over $R$ whose diagonal entries are all squares and whose canonical form is given as
    \[
    A\cong\begin{pmatrix}
        S_0 & & & & \\
        & \pi S_1 & & &\\
        & & \ddots & &\\
        & & & \pi^{e-1}S_{e-1} & \\
        & & & & \mathcal{O}
    \end{pmatrix},
    \]
    where each $S_i$ is an $n_i\times n_i$ symmetric unimodular matrix over $R$. Define
    \[
    r=\sum_{i}n_i.
    \]
    If $r>0$, $n_i=0$ for every $i\ge \lceil e/2\rceil$, and every diagonal entry of each nonempty block $\pi^iS_i$ is contained in $(\pi^{2i+2})$, then set $\delta=1$. Otherwise, set $\delta=0$. Then
    \[
    \nu(A)=r+\delta.
    \]
\end{theorem}
\begin{proof}
    By Proposition~\ref{congnu}, we may assume that $A=\bigoplus_{i=0}^{e-1}\pi^iS_i$. Then $d(A)=r$. Then,  we only need to show that the condition given in Lemma~\ref{lem-inv-mat-fac} is equivalent to the condition that $n_i=0$ for every $i\ge\lceil e/2\rceil$ and that every diagonal entry of each nonempty block $\pi^iS_i$ belongs to $(\pi^{2i+2})$. 
    
    Set
\[
J=\{z\in R~|~z^2=0\}=\left(\pi^{\lceil e/2\rceil}\right).
\]
Fix one vector $\mathbf{s}_0\in R^r$ such that $(\mathbf{s}_0)_i^2=A_{ii}$, where $(\mathbf{s}_0)_i$ denotes the $i$-th coordinate of $\mathbf{s}_0$. Then, for any $\mathbf{s}\in R^r$ such that $s_i^2=A_{ii}$, we have
\[
(s_i+(s_0)_i)^2=s_i^2+(s_0)_i^2=0,
\]
that is, $s_i+(s_0)_i\in J$ for every $i$, which gives $\mathbf{s}\in \mathbf{s}_0+J^r$. Then, by Lemma~\ref{lem-inv-mat-fac}, for even $r>0$,
\[
\nu(A)=r+1\quad\text{if and only if}\quad \mathbf{s}_0\in \pi\boldsymbol{\operatorname{im}}A\text{ and }J^r\subseteq \pi\boldsymbol{\operatorname{im}}A.
\]
Note that
\[
\pi\boldsymbol{\operatorname{im}}A=\bigoplus_{i:n_i>0}\left(\pi^{i+1}\right)^{n_i}
\]
since each nonempty $S_i$ is invertible. Therefore, $J^r\subseteq \pi\boldsymbol{\operatorname{im}}A$ if and only if $\lceil e/2\rceil\ge i+1$ for every $i$ with $n_i>0$, that is, $n_i=0$ for all $i\ge \lceil e/2\rceil$.

Similarly, $\mathbf{s}_0\in\pi\boldsymbol{\operatorname{im}}A$ if and only if every coordinate of $\mathbf{s}_0$ corresponding to the block $\pi^i S_i$ belongs to $(\pi^{i+1})$ for each $i$ with $n_i>0$. Let $\omega$ be any entry of $\mathbf{s}_0$ corresponding to the block $\pi^iS_i$. If $\omega\in (\pi^{i+1})$, then $\omega^2\in (\pi^{2i+2})$. Conversely, assume that $\omega\notin (\pi^{i+1})$. Write $\omega=\omega_0\pi^a$ for some unit $\omega_0$ and $a\le i<\lceil e/2\rceil$. Since $2a<e$, $\omega^2\ne 0$. Moreover, $2a<2i+2$, which implies that $\omega^2\notin(\pi^{2i+2})$. Therefore, $\mathbf{s}_0\in \pi\boldsymbol{\operatorname{im}} A$ if and only if every diagonal entry of each nonempty block $\pi^iS_i$ is contained in $(\pi^{2i+2})$.

Finally, we show that the two conditions defining $\delta=1$
imply that $r$ is even. For each nonempty block $\pi^i S_i$,
every diagonal entry $a$ of $S_i$ satisfies
\[
\pi^i a\in(\pi^{2i+2})\subseteq(\pi^{i+1}).
\]
Since $i<e$, this implies that $a\in(\pi)$.
Thus $\overline{S_i}$ is alternating.
Moreover, $\overline{S_i}$ is nonsingular because $S_i$
is unimodular. Hence each $n_i$ is even, and therefore
$r=\sum_i n_i$ is even. This completes the proof.
\end{proof}

\begin{example}
    Here, we show that both cases $\delta=0$ and $\delta=1$ in Theorem~\ref{two-character-main} can occur. In this example, $R=\mathbb{F}_2[u]/(u^3)$.
    \begin{enumerate}
        \item[(i)] Let $A=uH$. Then, there is no block such that $i\ge \lceil e/2\rceil=2$, and all diagonal entries of $uS_1=uH$ are zero and hence belong to $(u^4)=\{0\}$. Therefore, $\delta=1$, and $\nu(A)=r+\delta=2+1=3$. Indeed,
        \[
        A=\begin{pmatrix}
            0 & u\\
            u & 0
        \end{pmatrix}=\begin{pmatrix}
            u & u & 0\\
            1 & 0 & 1
        \end{pmatrix}\begin{pmatrix}
            u & u & 0\\
            1 & 0 & 1
        \end{pmatrix}^T.
        \]
        \item[(ii)] Let $A=u^2H$. Since $S_2=H\ne \mathcal{O}$ and $2\ge \lceil e/2\rceil=2$, we have $\delta=0$. Therefore, $\nu(A)=r+\delta=2$, and
        \[
        A=\begin{pmatrix}
            0 & u^2\\
            u^2 & 0
        \end{pmatrix}=\begin{pmatrix}
            1 & 1\\
            u^2 & 0
        \end{pmatrix}\begin{pmatrix}
            1 & 1\\
            u^2 & 0
        \end{pmatrix}^T.
        \]
    \end{enumerate}
\end{example}

We obtain \cite[Theorem 3.6]{AK-arXiv2} as a corollary of Theorem~\ref{two-character-main}.

\begin{corollary}
    Let $R=\mathbb{F}_q[u]/(u^2)$ where $q$ is even. For a nonzero symmetric matrix $A$ over $R$ such that $\nu(A)<\infty$, let
    \[
    A\cong PAP^T=\begin{pmatrix}
        S_0 & & \\ & uS_1 &\\& & \mathcal{O}
    \end{pmatrix}
    \]
    for some invertible matrix $P$, and unimodular matrices $S_0$ and $S_1$ over $R$. Let $r=\operatorname{rank}(\bar{S_0})$ and $\rho=\operatorname{rank}(\bar{S_1})$. Then
    \[
    \nu(A)=\begin{cases}
        r+1, & \mbox{if }\rho=0\mbox{ and }S_0\mbox{ is alternating},\\
        r+\rho, & \mbox{otherwise}.
    \end{cases}
    \]
    
\end{corollary}
\begin{proof}
    Since $e=2$, the condition that $n_i=0$ for every $i\ge\lceil e/2\rceil$ in Theorem~\ref{two-character-main} is equivalent to $\rho=0$. Therefore, $\delta=1$ precisely when $\rho=0$ and every diagonal entry of $S_0$ belongs to $(\pi^2)=\{0\}$, that is, $S_0$ is alternating. Then the result follows from Theorem~\ref{two-character-main}.
\end{proof}

\begin{theorem}\label{theorem-evenbound}
Let the characteristic of $R$ be even with $\operatorname{char}R>2$. Let $A$ be a nonempty symmetric matrix over $R$ whose diagonal entries are all squares in $R/2R$ and whose canonical form is given as
    \[
    A\cong\begin{pmatrix}
        S_0 & & & & \\
        & \pi S_1 & & &\\
        & & \ddots & &\\
        & & & \pi^{e-1}S_{e-1} & \\
        & & & & \mathcal{O}
    \end{pmatrix},
    \]
    where each $S_i$ is an $n_i\times n_i$ symmetric unimodular matrix over $R$. Define
    \[
    r=\sum_{i}n_i.
    \]
    Then
    \[
    r\le \nu(A)\le r+3.
    \]
\end{theorem}
\begin{proof}
    By Proposition~\ref{congnu}, we may assume that $A=\bigoplus_{i=0}^{e-1}\pi^iS_i$. Then $d(A)=r$. By equation~\ref{nu-inv-fac}, we have $r\le \nu(A)$. Therefore, we only need to show the upper bound.

    Assume that the characteristic of $R$ is $2^s$ for some $s>1$. By Remark~\ref{DVRlift}, there is a surjection $\varphi:\mathcal{D}\to R$ from a complete discrete valuation ring $\mathcal{D}$ with kernel $(\omega^e)$ where $(\omega)$ is the maximal ideal of $\mathcal{D}$. Suppose that $\operatorname{char}\mathcal{D}=p>0$. Then we have
    \[
    p\cdot 1_R=\varphi(p\cdot 1_\mathcal{D})=\varphi(0)=0.
    \]
    Then, $2^s$ divides $p$. Since $\mathcal{D}$ is an integral domain, $p$ must be a prime which is a contradiction. Thus, $\operatorname{char}\mathcal{D}=0$. It follows that the field of fractions $K=\operatorname{Frac}(\mathcal{D})$ is a field of characteristic zero.

    For each $S_i$, take a lift $\tilde{S_i}$ of $S_i$ over $\mathcal{D}$ which is also a unimodular symmetric matrix. Define $\tilde{A}=\bigoplus_{i=0}^{e-1}\omega^i\tilde{S_i}$. Since each $\tilde{S_i}$ is unimodular, $\tilde{A}$ is non-singular over $K$. By Proposition~\ref{prop-fac-exist}, $A=CC^T$ for some matrix $C$ over $R$. Note that for any lift $\tilde{C}$ of $C$ over $\mathcal{D}$,
    \[
    \tilde{C}\tilde{C}^T=\tilde{A}+\omega^eT=\tilde{A}(I_r+\omega^e\tilde{A}^{-1}T)
    \]
    for some symmetric matrix $T$ over $\mathcal{D}$. Since the inverse of $\tilde{A}$ over $K$ is 
    \[
    \tilde{A}^{-1}=\bigoplus_{i=0}^{e-1}\omega^{-i}\tilde{S_i}^{-1},
    \]
    we have $\omega^{e}\tilde{A}^{-1}\in \omega M_r(\mathcal{D})$. Thus, $I_r+\omega^e\tilde{A}^{-1}T$ is invertible over $\mathcal{D}$ and $\tilde{C}\tilde{C}^T$ is nonsingular over $K$. 
    
    Let $\mathbf{c}_1,\ldots,\mathbf{c}_m$ be the columns of $\tilde{C}$, and let
    $\mathbf{x}=(x_1,\ldots,x_r)$ be a column vector of indeterminates. Then
    \[
        \mathbf{x}^T\tilde{C}\tilde{C}^T\mathbf{x}
        =(\widetilde C^T\mathbf{x})^T(\widetilde C^T\mathbf{x})
        =\sum_{j=1}^m(c_j^T\mathbf{x})^2.
    \]
    Thus $x^T\tilde{C}\tilde{C}^Tx$ is a sum of squares of integral linear forms in
    $r$ variables over $\mathcal D$. Then, by Lemma~\ref{icaza-thm}, there exist $k\le r+3$ and vectors
    $\mathbf{b}_1,\ldots,\mathbf{b}_k\in\mathcal D^r$ such that
    \[
        \mathbf{x}^T\tilde{C}\tilde{C}^T\mathbf{x}=\sum_{j=1}^k(\mathbf{b}_j^T\mathbf{x})^2=\mathbf{x}^TBB^T\mathbf{x},
    \]
    where $B=[\mathbf{b}_1~|~\cdots~|~\mathbf{b}_k]$. This gives $(\tilde{C}\tilde{C}^T)_{ii}=(BB^T)_{ii}$ for each $i$. Since both $\tilde{C}\tilde{C}^T$ and $BB^T$ are symmetric, comparing the coefficients of $x_ix_j$ for $i\ne j$ gives $2(\tilde{C}\tilde{C}^T)_{ij}=2(BB^T)_{ij}$. Since $\mathcal{D}$ is an integral domain of characteristic zero, we may cancel $2$. Therefore, $\tilde{C}\tilde{C}^T=BB^T$ over $\mathcal{D}$. This gives
    \[
    A=CC^T=\varphi(\tilde{C}\tilde{C}^T)=\varphi(BB^T)=\varphi(B)\varphi(B)^T
    \]
    where $\varphi(B)$ has at most $r+3$ columns. This completes the proof.
\end{proof}

\begin{example}
    Let $R=\mathbb{Z}_4$. We present two examples showing that the bound in Theorem~\ref{theorem-evenbound} is tight.

    Let
    \[
    A_L=\begin{pmatrix}
        1 & 1 & 3 & 1 & 1 & 1\\
        1 & 2 & 0 & 2 & 2 & 2\\
        3 & 0 & 3 & 1 & 3 & 1\\
        1 & 2 & 1 & 0 & 1 & 3\\
        1 & 2 & 3 & 1 & 1 & 3\\
        1 & 2 & 1 & 3 & 3 & 3
    \end{pmatrix}\qquad\mbox{and}\qquad
    A_U=\begin{pmatrix}
        0 & 1 & 1 & 1 & 1 & 1\\
        1 & 2 & 0 & 2 & 2 & 2\\
        1 & 0 & 2 & 1 & 0 & 0\\
        1 & 2 & 1 & 0 & 1 & 3\\
        1 & 2 & 0 & 1 & 0 & 1\\
        1 & 2 & 0 & 3 & 1 & 0
    \end{pmatrix}
    \]
    Define
    \[
    P=\begin{pmatrix}
        1 & 0 & 0 & 0 & 0 & 0\\
        3 & 1 & 0 & 0 & 0 & 0\\
        2 &3 & 1 & 0 & 0 & 0\\
        2 & 0 & 3 & 1 & 0 & 0\\
        2 & 2 & 1 & 0 & 1 & 0\\
        0 & 2 & 0 & 0 & 1 & 1
    \end{pmatrix}
    \]
    Then we have
    \[
    A_L\cong PA_LP^T=I_4\oplus 2I_2\qquad\mbox{and}\qquad A_U\cong PA_UP^T=H\oplus H\oplus\begin{pmatrix}
        2 & 1\\1 & 2
    \end{pmatrix}.
    \]
    This gives $6\le\nu(A_L), \nu(A_U)\le 9$ by Theorem~\ref{theorem-evenbound}.

    Define
    \[
    L=\begin{pmatrix}
        1 & 0 & 0 & 0 & 0 & 0\\
        1 & 1 & 0 & 0 & 0 & 0\\
        3 & 1 & 1 & 0 & 0 & 0\\
        1 & 1 & 1 & 1 & 0 & 0\\
        1 & 1 & 3 & 0 & 1 & 1\\
        1 & 1 & 1 & 0 & 0 & 2
    \end{pmatrix}\qquad{and}\qquad
    U=\begin{pmatrix}
        0 & 0 & 0 & 0 & 1 & 1 & 1 & 0 & 1\\
        0 & 0 & 0 & 0 & 0 & 0 & 1 & 3 & 0\\
        1 & 0 & 0 & 0 & 0 & 0 & 2 & 2 & 3\\
        1 & 1 & 0 & 0 & 0 & 0 & 1 & 3 & 0\\
        0 & 3 & 1 & 0 & 0 & 0 & 1 & 3 & 0\\
        1 & 0 & 3 & 1 & 2 & 2 & 0 & 2 & 1
    \end{pmatrix}.
    \]
    Then $A_L=LL^T$ and $A_U=UU^T$. It follows that $\nu(A_L)=6$ and $\nu(A_U)\le 9$. 

    Now, we show that $\nu(A_U)\ge 9$. Suppose that $A_U=BB^T$ for a matrix $B$ with eight columns. Put $D=PB$, so that
    \[
    DD^T=H\oplus H\oplus \begin{pmatrix}
        2 & 1\\1 & 2
    \end{pmatrix}.
    \]
    Since $\bar{A_U}\cong H^3$ is invertible and $\bar{D}\bar{D}^T=H^3$, the rows of $\bar{D}$ are independent and the standard dot product on the space $\langle \bar{D}\rangle$ generated by rows of $\bar{D}$ is non-degenerate. For a vector $\mathbf{x}$ over $\mathbb{F}_2\cong \mathbb{Z}_4/2\mathbb{Z}_4$, let $\operatorname{wt}(\mathbf{x})$ denote its number of nonzero coordinates. Note that $\operatorname{wt}(\bar{D}_i)$ is even for each row $\bar{D}_i$ of $\bar{D}$. Therefore $\mathbf{1}_8\in \langle\bar{D}\rangle^\perp$, and since $\langle\bar{D}\rangle$ is nondegenerate, $\mathbf{1}_8\notin \langle\bar{D}\rangle$. Let $V\subseteq\mathbb{F}_2^8$ be the space of vectors with an even number of nonzero coordinates. Since $\dim V=7$ and $\dim \langle\bar{D}\rangle=6$, $\langle\bar{D}\rangle$ and $\mathbf{1}_8+\langle\bar{D}\rangle$ partition $V$. For a vector $\mathbf{u}\in \mathbb{F}_2^8$ with $\operatorname{wt}(\mathbf{u})=w$, we have
    \[
    \operatorname{wt}(\mathbf{u}+\mathbf{1}_8)=8-w.
    \]
    Therefore, adding $\mathbf{1}_8$ preserves the divisibility of the weight by four. Thus, the number of vectors in $\langle\bar{D}\rangle$ whose weight is divisible by four is
    \begin{equation}\label{eq-exam}
    \frac{1}{2}\left( \binom{8}{0}+\binom{8}{4}+\binom{8}{8}\right)=36.
    \end{equation}

    For a row vector $\mathbf{x}\in \mathbb{F}_2^6$, let $\tilde{\mathbf{x}}\in\mathbb{Z}_4^6$ be its lift obtained by mapping $0\mapsto 0$ and $1\mapsto 1$. Since an odd element of $\mathbb{Z}_4$ squares to one and an even element squares to $0$, we have
    \[
    \operatorname{wt}(\mathbf{x}\bar{D})\equiv (\tilde{x}D)(\tilde{x}D)^T=\tilde{x}DD^T\tilde{x}^T\equiv 2\widetilde{q(\mathbf{x})}\pmod 4
    \]
    where $q(\mathbf{x})=x_1x_2+x_3x_4+x_5+x_5x_6+x_6$ in $\mathbb{F}_2$. Since the map $\mathbf{x}\mapsto \mathbf{x}\bar{D}$ is bijective, the number of vectors $\mathbf{u}$ in $\langle\bar{D}\rangle$ with $\operatorname{wt}(\mathbf{u})=w$ such that $4|w$ is equal to $|\{\mathbf{x}\in \mathbb{F}_2^6~|~q(\mathbf{x})=0\}|$. For a pair $(a, b)\in\mathbb{F}_2^2$, the term $ab$ is zero on three pairs and one on one pair. The term $a+ab+b$ is zero only on $(0, 0)$. Therefore
    \[
    |\{\mathbf{x}\in \mathbb{F}_2^6~|~q(\mathbf{x})=0\}|=(3\times 3\times 1)+(3\times 1\times 3)+(1\times 3\times 3)+(1\times 1\times 1)=28,
    \]
    which contradicts~(\ref{eq-exam}). Therefore, there is no matrix $B$ such that $A_U=BB^T$ with $8$ columns, that is, $\nu(A_U)=9$.

    These two examples show that the bounds in Theorem~\ref{theorem-evenbound} are sharp.
\end{example}

\section{Applications to coding theory}
\subsection{Codes over finite chain rings}
Recently, the shortest embedding problem for linear codes has been actively studied in coding theory~\cite{A-2026,AKKLW-arXiv1,AK-arXiv2,AKS-2026,KC-2022,KKL-2021,WL-2026}. In this section, we show how minimal matrix factorization can be applied to the shortest embedding problem. We begin with a brief introduction to coding theory and the shortest embedding problem.

Let $R$ be a finite commutative chain ring. Let $(\pi)$ be the maximal ideal of $R$, and $e$ be the nilpotency index of $\pi$. A \textit{code} $\mathcal{C}$ of length $n$ over $R$ is a subset of $R^n$, and its elements are called \textit{codewords}. If $\mathcal{C}$ is an $R$-submodule of $R^n$, then it is called a \textit{linear code} over $R$. A generator matrix of a linear code $\mathcal{C}$ over $R$ is a matrix whose rows form a minimal generating set of $\mathcal{C}$. Two codes $\mathcal{C}_1$ and $\mathcal{C}_2$ over $R$ are equivalent if there exists a permutation of coordinates $\sigma$ such that $\sigma\mathcal{C}_1=\mathcal{C}_2$. Norton and S\u{a}l\u{a}gean~\cite{NS-2000-1} showed that every linear code $\mathcal{C}$ over $R$ is equivalent to a code with a generator matrix of the form
\[
G=\begin{pmatrix}
    I_{k_1} & A_{1,1} & A_{1, 2} & \cdots & A_{1, e-2} & A_{1, e-1} & A_{1, e}\\
    \mathcal{O} & \pi I_{k_2} & \pi A_{2, 2} & \cdots & \pi A_{2, e-2} & \pi A_{2, e-1} & \pi A_{2, e}\\
    \vdots & \vdots & \vdots & \ddots & \vdots & \vdots & \vdots\\
    \mathcal{O} & \mathcal{O} & \mathcal{O} & \cdots & \pi^{e-2}I_{k_{e-1}} & \pi^{e-2} A_{e-1, e-1} & \pi^{e-2}A_{e-1, e}\\
    \mathcal{O} & \mathcal{O} & \mathcal{O} & \cdots & \mathcal{O} & \pi^{e-1}I_{k_e} & \pi^{e-1}A_{e, e}
\end{pmatrix}
\]
for some nonnegative integers $k_1, \ldots, k_e$ and for some matrices $A_{1, 1},\ldots, A_{e, e}$ over $R$. Then, $\mathcal{C}$ is called a code of \textit{type $\{k_1, \ldots, k_e\}$}.

For a code $\mathcal{C}$ of length $n$ over $R$, the \textit{dual} $\mathcal{C}^\perp$ of $\mathcal{C}$ is given as
\[
\mathcal{C}^\perp=\{\mathbf{x}\in R^n~|~\mathbf{x}\cdot \mathbf{c}=0\mbox{ for all } \mathbf{c}\in \mathcal{C}\}
\]
where $\cdot$ is the standard dot product. It is known that if the type of $\mathcal{C}$ is $\{k_1, \ldots, k_e\}$, then the type of $\mathcal{C}^\perp$ is $\{n-(k_1+\cdots +k_e), k_e, k_{e-1}, \ldots, k_2\}$. A code $\mathcal{C}$ over $R$ is called a \textit{self-orthogonal code} if $\mathcal{C}\subseteq \mathcal{C}^\perp$, and a \textit{self-dual code} if $\mathcal{C}=\mathcal{C}^\perp$. Indeed, for a linear code $\mathcal{C}$ over $R$ with generator matrix $G$, $\mathcal{C}$ is self-orthogonal if and only if $GG^T=\mathcal{O}$.

Let $F=\mathbb{F}_{q}=R/(\pi)$ be the residue field of $R$. For an element $\mathbf{x}\in R^n$, we refer to $\mathbf{x}$ as a vector, following the convention in coding theory, even though $R^n$ is not necessarily a vector space. For a vector $\mathbf{x}=(x_1, \ldots, x_n)\in R^n$, Greferath and Schmidt~\cite{GS-1999} defined its \textit{homogeneous weight} as
\[
\operatorname{wt}_{hom}(\mathbf{x})=\sum_{i=1}^n\operatorname{wt}_{hom}(x_i)
\]
where
\[
\operatorname{wt}_{hom}(x_i)=\begin{cases}
    q^{e-2}(q-1), & \mbox{if }x_i\in R\backslash R\pi^{e-1},\\
    q^{e-1}, & \mbox{if }x_i\in R\pi^{e-1}\backslash \{0\},\\
    0, & \mbox{otherwise}.
\end{cases}
\]
Moreover, for any nonzero ideal $I\subseteq R$,
\[
\frac{1}{|I|}\sum_{x\in I}\operatorname{wt}_{hom}(x)=\lambda
\]
where $\lambda=q^{e-2}(q-1)$. The \textit{homogeneous distance} $d_{hom}(\mathbf{x}_1, \mathbf{x}_2)$ between two vectors $\mathbf{x}_1$ and $\mathbf{x}_2$ in $R^n$ is defined as
\[
d_{hom}(\mathbf{x}_1, \mathbf{x}_2)=\operatorname{wt}_{hom}(\mathbf{x}_1-\mathbf{x}_2).
\]
The \textit{Hamming weight} $\operatorname{wt}_{Ham}(\mathbf{x})$ of a vector $\mathbf{x}\in R^n$ is the number of nonzero coordinates in $\mathbf{x}$, and the \textit{Hamming distance} $d_{Ham}(\mathbf{x}_1, \mathbf{x}_2)$ between two vectors $\mathbf{x}_1$ and $\mathbf{x}_2$ in $R^n$ is defined as
\[
d_{Ham}(\mathbf{x}_1, \mathbf{x}_2)=\operatorname{wt}_{Ham}(\mathbf{x}_1-\mathbf{x}_2).
\]
When $e=1$, the ring $R$ is a field, and the homogeneous weight coincides with Hamming weight. For a code $\mathcal{C}$ over $R$, the \textit{minimum homogeneous (resp., Hamming) distance} of $\mathcal{C}$ is the minimum of the homogeneous (resp., Hamming) distance between any two distinct codewords in $\mathcal{C}$. We denote them by $d_{\mathrm{hom}}(\mathcal{C})$ and $d_{\mathrm{Ham}}(\mathcal{C})$, respectively. The homogeneous weight is commonly used for codes over finite chain rings
because the Gray map introduced below preserves homogeneous distance as
Hamming distance.

Let $\{0\}\subseteq T\subseteq R$ be a set of representatives for the equivalence classes of $R/(\pi)$. Then, Norton and S\u{a}l\u{a}gean~\cite{NS-2000-1} showed that every element $r\in R$ is uniquely represented as
\[
r=r_0+r_1\pi +r_2\pi^2+\cdots +r_{e-1}\pi^{e-1}
\]
for some $r_0, r_1, \ldots, r_{e-1}\in T$. Fix a primitive element $\alpha$ of $F$. Set
\[
u=(0, \alpha, \alpha^2, \ldots, \alpha^{q-1})\in F^q\qquad\mbox{and}\qquad v=(1, \ldots, 1)\in F^q.
\]
For $0\le i\le e-1$, define
\[
c_i=(v+\delta_{i, 0}(u-v))\otimes \cdots \otimes (v+\delta_{i, e-2}(u-v)).
\]
Then $c_i\in F^{q^{e-1}}$ for each $i$, and
\[
c_0=u\otimes v\otimes \cdots\otimes v,\quad c_1=v\otimes u\otimes v\otimes \cdots \otimes v,\quad\cdots\quad c_{e-1}=v\otimes \cdots \otimes v.
\]
Define $\gamma:R\to F^{q^{e-1}}$ by
\[
\gamma(r)=\overline{r_0}c_0+\cdots +\overline{r_{e-1}}c_{e-1}
\]
for every $r\in R$, where $\overline{r_i}$ is the reduction of $r_i$ modulo $(\pi)$ for each $i$. Greferath and Schmidt~\cite{GS-1999} defined the \textit{Gray map} $\Phi:R^n\to F^{nq^{e-1}}$ as
\[
\Phi(\mathbf{x})=(\gamma(x_1)~|~\cdots~|~\gamma(x_n))
\]
for every $\mathbf{x}=(x_1, \ldots, x_n)\in R^n$. They also showed that the map $\Phi$ is an isometry, that is,
\[
d_{hom}(\mathbf{x}, \mathbf{y})=d_{Ham}(\Phi(\mathbf{x}), \Phi(\mathbf{y}))
\]
for every $\mathbf{x},\mathbf{y}\in R^n$. Therefore, for a code $\mathcal{C}$ over $R$,
\[
d_{hom}(\mathcal{C})=d_{Ham}(\Phi(\mathcal{C})).
\]

\subsection{Shortest self-orthogonal embedding}
For a code $\mathcal{C}$ over $R$ with generator matrix $G$, a \textit{self-orthogonal embedding} $\tilde{C}$ of $\mathcal{C}$ is a self-orthogonal code over $R$, generated by
\[
\tilde{G}=[G~|~B]
\]
for some matrix $B$ over $R$. A \textit{shortest self-orthogonal embedding} of $\mathcal{C}$ is a self-orthogonal embedding of $\mathcal{C}$ whose length is the minimum among the lengths of all self-orthogonal embeddings of $\mathcal{C}$. We denote the length of a shortest self-orthogonal embedding of $\mathcal{C}$ by $n_s(\mathcal{C})$.

Note that $\tilde{\mathcal{C}}$ is self-orthogonal if and only if
\[
\tilde{G}\tilde{G}^T=GG^T+BB^T=\mathcal{O},
\]
that is, $GG^T=-BB^T$. Therefore, determining the length of a shortest self-orthogonal embedding of $\mathcal{C}$ is equivalent to determining the minimum number of columns of a matrix $B$ over $R$ such that $-GG^T=BB^T$, that is, finding $\nu(-GG^T)$. Hence, we have the following theorem.

\begin{theorem}\label{SO_embedding_length_thm}
    Let $\mathcal{C}$ be a code of length $n$ over $R$ with generator matrix $G$. Assume that $\mathcal{C}$ is not self-orthogonal. Let
    \[
    -GG^T\cong\begin{pmatrix}
        S_0 & & & & \\
        & \pi S_1 & & &\\
        & & \ddots & &\\
        & & & \pi^{e-1}S_{e-1} & \\
        & & & & \mathcal{O}
    \end{pmatrix},
    \]
    where each $S_i$ is an $n_i\times n_i$ symmetric unimodular matrix over $R$. Define $r=\sum_{i}n_i$. Then the following statements hold:
    \begin{enumerate}
        \item If the characteristic of $R$ is odd, then
        \[
        n_s(\mathcal{C})=n+r+\frac{1-\chi(\Delta)}{2}+a.
        \]
        Here, $\Delta=(-1)^{(r_o+a)/2}\det\bar{A_e}$ where $r_e=\sum_{i:even}n_i$, $r_o=\sum_{i:odd}n_i$, $a$ is the anisotropic dimension of $\bigoplus_{i:odd}\bar{S_i}$, and $\chi$ is the map defined as
        \[
        \chi(x)=\begin{cases}
            1, & \text{if }x\in (F^\times)^2,\\
            -1, & \text{if }x\notin (F^\times)^2.
        \end{cases}
        \]
        \item If the characteristic of $R$ is two, then
        \[
        n_s(\mathcal{C})=n+r+\delta
        \]
        where $\delta=1$ if $n_i=0$ for every $i\ge \lceil e/2\rceil$ and every diagonal entry of each nonempty block $\pi^iS_i$ is contained in $(\pi^{2i+2})$, and $\delta=0$ otherwise.
        \item If the characteristic of $R$ is even and greater than $2$, then
        \[
        n+r\le n_s(\mathcal{C})\le n+r+3.
        \]
        
    \end{enumerate}
    \begin{proof}
        Let the characteristic of $R$ be even. In $R/2R$, we have
        \[
        \overline{(-GG^T)_{ii}}=-\sum_{j}\overline{G_{ij}^2}=\sum_j\overline{G_{ij}^2}=\left(\sum_{j}\overline{G_{ij}}\right)^2.
        \]
        Therefore, any diagonal entry of $-GG^T$ is square in $R/2R$. Then the result follows immediately from Theorem~\ref{odd-character-main}, Theorem~\ref{two-character-main}, Theorem~\ref{theorem-evenbound}, and Proposition~\ref{prop-fac-exist}.
    \end{proof}
\end{theorem}

\begin{example}\label{code-ex-1}
    Let $\mathcal{C}$ be a code over $R=\mathbb{F}_2[u]/(u^3)$ with generator matrix $G=G_0+uG_1+u^2G_2$ where
    \[
    G_0=\left(
    \begin{array}{*{15}{c}}
    1&0&0&1&0&0&1&1&0&1&1&1&0&1&0\\
    1&1&1&0&1&0&0&1&1&0&0&0&0&0&0\\
    0&0&0&0&0&0&0&0&0&0&0&0&0&0&0\\
    0&0&0&0&0&0&0&0&0&0&0&0&0&0&0\\
    0&0&0&0&0&0&0&0&0&0&0&0&0&0&0
    \end{array}
    \right),
    \]
    \[
    G_1=\left(
    \begin{array}{*{15}{c}}
    0&0&0&1&0&1&1&0&0&1&0&1&1&0&0\\
    1&1&0&1&1&1&0&0&1&0&0&1&1&1&0\\
    0&0&0&0&0&0&0&0&0&0&0&0&0&0&0\\
    0&0&0&0&0&0&0&0&0&0&0&0&0&0&0\\
    0&0&0&0&0&0&0&0&0&0&0&0&0&0&0
    \end{array}
    \right),
    \]
    and
    \[
    G_2=\left(
    \begin{array}{*{15}{c}}
    1&0&0&1&1&0&1&0&0&0&0&0&1&1&0\\
    1&1&1&0&1&0&1&0&0&0&0&1&1&1&0\\
    1&1&1&0&0&1&1&0&0&0&1&0&0&1&0\\
    0&0&1&0&0&0&0&0&1&0&1&1&1&1&0\\
    1&0&1&0&1&1&0&1&1&1&1&0&0&1&1
    \end{array}
    \right).
    \]
    Then $d_{hom}(\mathcal{C})=20$. Let
    \[
    P=\left(
    \begin{array}{cccccc}
    1&0&0&0&0\\
    0&1&0&0&0\\
    0&0&1&0&0\\
    0&0&0&1&0\\
    0&0&1&1&1
    \end{array}
    \right).
    \]
    Then we have
    \[
    P(-GG^T)P^T=u^2P
    \begin{pmatrix}
    0 & 0  & 0 & 1 & 1\\
    0 & 1 & 1 & 0 & 1\\
    0 & 1 & 0 & 0 & 0\\
    1 & 0 & 0 & 0 & 0\\
    1 & 1 & 0 & 0 & 0
    \end{pmatrix}
    P^T=u^2S_2\oplus[0],\qquad S_2=\begin{pmatrix}
        0 & 0 & 0 & 1\\
        0 & 1 & 1 & 0\\
        0 & 1 & 0 & 0\\
        1 & 0 & 0 & 0\\
    \end{pmatrix}.
    \]
    Since $2\ge \lceil 3/2\rceil$ and $n_2\ne 0$, we have $\delta=0$, and $\nu(-GG^T)=r+\delta=4$. Therefore, $n_s(\mathcal{C})=15+4=19$. In particular,
    \[
    \tilde{G}=[G~|~B]
    \]
    where
    \[
    B=\begin{pmatrix}
    1&1+u&1&1+u+u^2\\
    u+u^2&1&1+u^2&0\\
    u^2&0&u^2&0\\
    0&u^2&u^2&u^2\\
    u^2&0&u^2&u^2
    \end{pmatrix}
    \]
    generates a self-orthogonal code $\tilde{C}$ over $R$ with $d_{hom}(\tilde{\mathcal{C}})=32$, and its Gray image is a $[76, 9, 32]$ code $\tilde{\mathcal{C}}_{\mathrm{Gray}}$ over $\mathbb{F}_2$ with generator matrix
    \[
    G_{\mathrm{Gray}}=\left(
    \begin{array}{*{19}{c}}
    F&F&F&0&0&F&F&0&0&0&F&0&0&F&0&F&0&F&0\\
    0&0&F&0&0&0&0&0&F&0&F&F&F&F&0&0&F&F&F\\
    F&0&F&0&F&F&0&F&F&F&F&0&0&F&F&F&0&F&F\\
    F&0&0&F&0&0&F&F&0&F&F&F&0&F&0&F&F&F&F\\
    F&F&F&0&F&0&0&F&F&0&0&0&0&0&0&0&F&F&0\\
    5&0&0&A&0&F&A&5&0&A&5&A&F&5&0&5&A&5&A\\
    A&A&5&F&A&F&0&5&A&0&0&F&F&F&0&F&5&5&0\\
    C&0&0&9&F&5&9&3&0&6&3&6&A&C&0&3&6&3&9\\
    9&9&C&5&9&5&F&3&6&0&0&A&A&A&0&A&3&C&0
    \end{array}
    \right).
    \]
    Here, $G_{\mathrm{Gray}}$ is presented in hexadecimal format. In particular, $\tilde{\mathcal{C}}_{\mathrm{Gray}}$ is a self-orthogonal code. Kurz~\cite{K-2026} showed that the minimum possible length of a self-orthogonal code with dimension $9$ and minimum distance $34$ is $77$. Therefore, $\tilde{\mathcal{C}}_{\mathrm{Gray}}$ is an optimal self-orthogonal code.
\end{example}

\begin{example}\label{code-ex-2}
    Let $\mathcal{C}$ be a code over $R=\mathbb{Z}_9$ with generator matrix
    \[
    G=\begin{pmatrix}
        1 & 4 & 0 & 3 & 6 & 6\\
        3 & 0 & 4 & 4 & 1 & 3\\
        0 & 3 & 6 & 3 & 6 & 0
    \end{pmatrix}.
    \]
    Then $d_{hom}(\mathcal{C})=6$. Let 
    \[
    P=\left(
    \begin{matrix}
    1&0&0\\
    3&1&0\\
    0&8&1
    \end{matrix}
    \right).
    \]
    Then
    \[
    P(-GG^T)P^T=P\begin{pmatrix}
        1 & 6 & 6\\
        6 & 3 & 3\\
        6 & 3 & 0
    \end{pmatrix}P^T=\begin{pmatrix}
        1 & 0 & 0\\
        0 & 3 & 0\\
        0 & 0 & 6
    \end{pmatrix}.
    \]
    Since
    \[
    \bar{S}_1=\begin{pmatrix}
        1 & 0\\
        0 & 2
    \end{pmatrix}=\begin{pmatrix}
        2 & 1\\1 & 1
    \end{pmatrix}\begin{pmatrix}
        0 & 1\\1 & 0
    \end{pmatrix}\begin{pmatrix}
        2 & 1\\1 & 1
    \end{pmatrix}^T,
    \]
    $\bar{S}_1\cong H$ which implies that the anisotropic dimension $a$ of $\bar{S}_1$ over $F=R/(3)=\mathbb{F}_3$ is zero. Also, we have
    \[
    \Delta=(-1)^{(r_o+a)/2}\det \bar{A}_e=-1\cdot 1=-1.
    \]
    Therefore,
    \[
    \nu(-GG^T)=r+\frac{1-\chi(\Delta)}{2}+a=3+1+0=4,
    \]
    and $n_s(\mathcal{C})=6+4=10$. Indeed
    \[
    \tilde{G}=[G~|~B]
    \]
    where
    \[
    B=\begin{pmatrix}
        1 & 6 & 0 & 6\\
        3 & 1 & 7 & 4\\
        6 & 3 & 0 & 0
    \end{pmatrix}
    \]
    generates a self-orthogonal code $\tilde{C}$ over $R$ with $d_{hom}(\tilde{\mathcal{C}})=9$, and its Gray image is a $[30, 5, 9]$ code $\tilde{\mathcal{C}}_{\mathrm{Gray}}$ over $\mathbb{F}_3$ with generator matrix
    {
    \setlength{\arraycolsep}{1.5pt}
    \[
    G_{\mathrm{Gray}}=\left(
    \begin{array}{*{30}{c}}
    0&0&0&1&1&1&2&2&2&1&1&1&2&2&2&0&0&0&2&2&2&1&1&1&0&0&0&0&0&0\\
    1&1&1&0&0&0&1&0&2&1&0&2&0&2&1&1&1&1&1&1&1&0&2&1&2&1&0&1&0&2\\
    0&0&0&0&0&0&1&1&1&1&1&1&1&1&1&0&0&0&0&0&0&1&1&1&1&1&1&1&1&1\\
    0&2&1&1&0&2&0&0&0&1&1&1&2&2&2&2&2&2&0&2&1&2&2&2&0&0&0&2&2&2\\
    1&1&1&1&1&1&0&0&0&0&0&0&0&0&0&0&0&0&1&1&1&0&0&0&0&0&0&0&0&0
    \end{array}
    \right).
    \]
    }
    By shortening $\tilde{\mathcal{C}}_{\mathrm{Gray}}$ at the $19$th coordinate, we obtain a $[29,4,18]$ code over $\mathbb{F}_3$, which is optimal by~\cite{Grassl2026}.
\end{example}

The following theorem generalizes~\cite[Theorem 5.1]{AK-arXiv2} to finite chain rings, and the proof follows the same argument.
\begin{theorem}
    Let $\mathcal{C}$ be a self-orthogonal code over $R$ of type $\{k_1,\ldots, k_e\}$ where $k_1>0$. Let $n$ be the length of $\mathcal{C}$. For an integer $n_0$ satisfying
    \[
    n-k_1\le n_0<n,
    \]
    there is a code $\mathcal{C}_0$ of length $n_0$ over $R$ such that $\mathcal{C}$ is equivalent to a shortest self-orthogonal embedding of $\mathcal{C}_0$.
\end{theorem}
\begin{proof}
    Let $G$ be a generator matrix of $\mathcal{C}$ given as
    \[
    G=\begin{pmatrix}
        I_{k_1} & A_{1,1} & A_{1, 2} & \cdots & A_{1, e-2} & A_{1, e-1} & A_{1, e}\\
        \mathcal{O} & \pi I_{k_2} & \pi A_{2, 2} & \cdots & \pi A_{2, e-2} & \pi A_{2, e-1} & \pi A_{2, e}\\
        \vdots & \vdots & \vdots & \ddots & \vdots & \vdots & \vdots\\
        \mathcal{O} & \mathcal{O} & \mathcal{O} & \cdots & \pi^{e-2}I_{k_{e-1}} & \pi^{e-2} A_{e-1, e-1} & \pi^{e-2}A_{e-1, e}\\
        \mathcal{O} & \mathcal{O} & \mathcal{O} & \cdots & \mathcal{O} & \pi^{e-1}I_{k_e} & \pi^{e-1}A_{e, e}
    \end{pmatrix}
    \]
    Let $t=n-n_0$, so that $1\le t\le k_1$. Select $t$ columns among the first $k_1$ coordinates, and permute them to the last $t$ positions. After permutation, write
    \[
    G=[G_0~|~B]
    \]
    where $B$ consists of these $t$ columns. Then the columns of $B$ are distinct standard basis vectors, and $B^TB=I_t$.

    Let $\mathcal{C}_0$ be the code generated by $G_0$, and let $\rho:\mathcal{C}\to \mathcal{C}_0$ be the puncturing map on the last $t$ coordinates. Clearly, $\rho$ is surjective. For $\mathbf{c}\in \mathcal{C}$, if $\mathbf{c}\in \ker\rho$, then $\mathbf{c}=(\mathbf{0}, \mathbf{z})$ for some $\mathbf{z}\in R^t$. Since $\mathcal{C}$ is self-orthogonal, we have
    \[
    \mathbf{z}=\mathbf{z}B^TB=\mathbf{c}G^TB=\mathbf{0}.
    \]
    Therefore, $\rho$ is an $R$-module isomorphism, and $\mathcal{C}_0$ has the same type as $\mathcal{C}$. Moreover, since the rows of $G$ form a minimal generating set of $\mathcal{C}$, the images under $\rho$ of the rows of $G$ form a minimal generating set of $\mathcal{C}_0$. Therefore, $\mathcal{C}$ is a self-orthogonal embedding of $\mathcal{C}_0$.

    Next, we prove that $\mathcal{C}$ is a shortest self-orthogonal embedding of $\mathcal{C}_0$. Note that
    \[
    \mathcal{O}=GG^T=G_0G_0^T+BB^T.
    \]
    Suppose that $[G_0~|~X]$ generates a self-orthogonal embedding of $\mathcal{C}_0$, where $X$ has $m$ columns. Since $XX^T=-G_0G_0^T=BB^T$, by reducing modulo $(\pi)$, we have
    \[
    t=\operatorname{rank}_F(\bar{B}\bar{B}^T)=\operatorname{rank}_F(\bar{X}\bar{X}^T)\le \operatorname{rank}_F(\bar{X})\le m.
    \]
    This implies that $\mathcal{C}$ is a shortest self-orthogonal embedding of $\mathcal{C}_0$.
\end{proof}

\section{Conclusion}
In this paper, we investigated the minimal matrix factorization problem over finite chain rings and its applications to coding theory. For finite chain rings of odd characteristic, we showed the existence of a factorization $A=BB^T$ for every symmetric matrix $A$ and characterized the minimum number of columns of $B$ using a canonical form of $A$ under matrix congruence. For finite chain rings of even characteristic, we obtained conditions for the existence of such a factorization in terms of the diagonal entries of $A$, and obtained tight bounds on the minimum number of columns of $B$ based on the canonical form of $A$. In particular, for rings of characteristic two, we determined the exact minimum number of columns through conditions on the diagonal entries of $A$. We applied these results to the shortest self-orthogonal embedding problem for linear codes over finite chain rings. We determined the exact minimum number of appended columns when the characteristic is odd or two, and obtained bounds when the characteristic is even and greater than two.

Possible directions for future research include extending these results from finite chain rings to more general finite Frobenius rings and developing algorithms for finding matrix factorizations that yield self-orthogonal codes with better minimum distances.

\section*{Acknowledgement}
This research (J.-L. Kim) was supported in part by the BK21 FOUR (Fostering Outstanding Universities for Research) funded by the Ministry of Education (MOE, Korea), National Research Foundation of Korea (NRF) under Grant No. 4120240415042, National Research Foundation of Korea under Grant No. RS-2024-NR121331, and by Basic Science Research Program through the National Research Foundation of Korea (NRF) funded by the Ministry of Science and ICT under Grant No. RS-2025-24534992 and Global - Learning \& Academic research institution for Master’s·PhD students, and Postdocs (LAMP) Program of the National Research Foundation of Korea (NRF) grant funded by the Ministry of Education (No. RS-2024-00441954).

H. Liu and J. Luo are supported by NSFC (Grant Nos. 12441102,12271199,12171191).

\end{document}